\documentclass[sigconf, nonacm]{acmart}

\usepackage{makecell}
\usepackage{graphicx}
\usepackage{balance}  % for  \balance command ON LAST PAGE  (only
\usepackage{pbalance}
\usepackage{tikz}
\usepackage{xcolor}

\usepackage{color}
\usepackage{xcolor} % dvipsnames is passed before \documentclass
\usepackage{multirow}
\usepackage{subfigure}
\usepackage[export]{adjustbox}
\usepackage{enumitem}
\usepackage{textcomp}
\usepackage{subcaption}
\usepackage{hhline}
\usepackage{balance}
\usepackage{colortbl}
\usepackage{units}
\usepackage{marginnote}
\usepackage{pgfplotstable,array}
\usepackage{marginnote}
\usepackage{float}
\usepackage{pgfplots}
\usepackage{pgf,tikz}
\usepackage{mathtools}
\usepackage{xstring}
\usepackage{pifont}
\usepackage{cuted}

\usepackage{needspace}
\usepackage{balance}
\usepackage{amsmath}

\usepackage{enumitem}
\setlist{noitemsep, topsep=0pt, parsep=0pt, partopsep=0pt}

\usetikzlibrary{spy}
\usetikzlibrary{patterns}

\usepackage{xspace}

\newcommand{\stitle}[1]{\vspace{0.8ex}\noindent\textup{\textbf{#1}}}

\usepackage{algorithmicx}
\usepackage{algorithm}
\usepackage{algpseudocode}
\usepackage{listings}

\newtheorem{theorem}{Theorem}
\newtheorem{definition}{Definition}
\newtheorem{example}{Example}
\newtheorem{lemma}{Lemma}
\newtheorem{proposition}{Proposition}

\newtheorem{assumption}{Assumption}

\newcommand{\hide}[1]{}

\usepackage{stmaryrd}
\newcommand{\sem}[1]{\llbracket #1\rrbracket}
\newcommand{\bag}[1]{\{\!\!\{\,#1\,\}\!\!\}}
\newcommand{\rec}[2]{\langle #1,#2\rangle}

\newcommand{\name}{CAPS\xspace}

\AtBeginDocument{%
  }

\usepackage{pvldb}% VLDB/PVLDB formatting overrides, see pvldb.sty for details.
\renewcommand\vldbdoi{XX.XX/XXX.XX}
\renewcommand\vldbpages{XXX-XXX}
\renewcommand\vldbavailabilityurl{https://github.com/kosyfakicse/VLDB2027-CAPS} 

\begin{document}
\title{How-Much Provenance for Streaming Dataflows}

%%
%% The "author" command and its associated commands are used to define the authors and their affiliations.
\author{Chrysanthi Kosyfaki}
\affiliation{%
  \institution{HKUST}
  \city{Hong Kong}
  %\state{Ireland}
  \country{China}
}
\email{ckosyfaki@cse.ust.hk}

\author{Panagiotis Simatis}
\affiliation{%
  \institution{University of Ioannina}
  \city{Ioannina}
  %\state{Ireland}
  \country{Greece}
}
\email{p.simatis@uoi.gr}

\author{Nikos Mamoulis}
\affiliation{%
  \institution{University of Ioannina}
  \city{Ioannina}
  %\state{Ireland}
  \country{Greece}
}
\email{nikos@cs.uoi.gr}

\begin{abstract}
Streaming dataflows transform tuples from a set of sources into outputs at a set of sinks. We propose \textit{how-much provenance}, which reports how much data each source contributed to an output tuple, or to all tuples that a sink produced during a time range; e.g., how many taxi-trip contributions from each borough support an hourly traffic report. Such answers
directly 
serve monitoring, debugging, and auditing, and require no tuple-level tracking. We define how-much provenance over declared \textit{channels} (sources, predicates over their tuples, or the paths these follow)
and characterize it as an image of how-provenance that forgets tuple
identities but keeps their multiplicities.
We instrument operators to compute it during processing with one counter per channel and output.
%meta-data within a constant factor of the worst-case optimum.}
% , with $O(m)$ meta-data per tuple for $m$ channels, independently of the number of contributing tuples.} 
Since sink outputs accumulate over time, we also define \textit{temporal} and \textit{versioning} how-much provenance; the latter contrasts the contribution of a channel across time ranges. We design a
two-tier
temporal index that tolerates out-of-order outputs under watermarks,
stores provenance meta-data as prefix sums, and answers temporal
queries in logarithmic time, with or without expiration of old
meta-data. Experiments on two real-world datasets (NYC taxi trips and
Twitter/X) and the NEXMark benchmark show that our approach captures
how-much provenance with less overhead than fine-grained provenance
and a polynomial-annotation baseline,
%(below 5\% on five of our six dataflows),
and that its prefix sums answer temporal queries orders of magnitude
faster.
%than these baselines.
\end{abstract}

\maketitle

\vldbtopmatter

%\vspace{-2mm}
\section{Introduction} \label{sec:intro}
  Modern data-intensive applications are built as dataflows: data enters from a set of sources, is filtered, transformed, and combined by a directed acyclic graph (DAG) of operators, and exits at a set of sinks. Dataflows take many forms. In streaming systems, they are continuous queries that consume their inputs indefinitely \cite{DBLP:conf/cidr/AbadiABCCHLMRRTXZ05, DBLP:journals/pvldb/CarboneEFHRT17, DBLP:conf/sigmod/CarboneFKK20, DBLP:journals/vldb/FragkoulisCKK24,DBLP:conf/semweb/PhuocDPBEF12}. In data warehousing, they are ETL pipelines that extract data from operational sources, transform it, and load it into data lakes \cite{DBLP:books/daglib/p/Vassiliadis11, DBLP:journals/pvldb/KossmannWLTCKM23, DBLP:journals/corr/abs-2406-08335}. In system observability, they are the telemetry pipelines that aggregate metrics, logs, and traces from thousands of services and route them to alerting and dashboard sinks \cite{karumuri2021towards, solleza2025loom}. 

\begin{figure}[ht]
    \centering
    %\vspace{-3mm}
% \includegraphics[width=0.7\columnwidth]{sigmod/impact_dag.pdf}
% OPTIONAL (space): the former Figure 3 was removed; if wanted, add the vectors
% of Example 2 to this figure: r1, r2 carry (1,0); r3, r4 carry (0,1); A1 emits
% (1,0), A2 emits (1,2), K receives (2,2).
\includegraphics[width=0.9\linewidth]{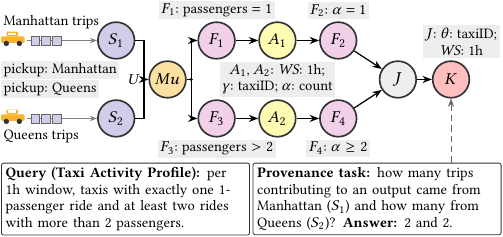} % TikZ source: figures/intro_v2.tex, drawn at column width (no scaling)
\vspace{-1mm}
\caption{How-much provenance example - NYC taxi dataset.}
\label{fig:intro}
\end{figure}

% Data provenance relates the tuples at the sinks (i.e., dataflow outputs) to the data at the sources (i.e., dataflow input data). 
%Its most studied form is 
\stitle{Motivation.}
Fine-grained data provenance is a well-studied problem~\cite{DBLP:conf/btw/GlavicEFT11,  DBLP:conf/debs/GlavicEFT13, DBLP:conf/dmsn/HuqWA10, DBLP:journals/pc/Palyvos-Giannas19, DBLP:journals/pvldb/Palyvos-Giannas20, DBLP:journals/pvldb/Palyvos-Giannas22, DBLP:journals/pacmmod/YamadaKSAM25},
% , 
which 
identifies the dataflow source tuples that contributed to the production of an item at a sink. %while it is the right tool for linking individual results to individual input tuples, it is overqualified 
%when we only look for
%summarized provenance information for one or more dataflow outputs. 
%\stitle{How-much provenance.}
In this paper, we define and study 
\textit{how-much provenance}: the degree to which each source, or each data processing path, contributed to a sink tuple or to the tuples at a sink produced during a time window. 
Figure \ref{fig:intro} illustrates a dataflow which processes NYC taxi trip records~\cite{nyc_tlc_trip_data}.
% \footnote{https://www.nyc.gov/site/tlc/about/tlc-trip-record-data.page}. 
Two trip streams, $S_1$ and $S_2$, are produced by sources in Manhattan and Queens, respectively. The dataflow reports, within each 1h window, the taxis that executed exactly one 1-passenger ride and at least two rides carrying more than two passengers each. The two streams are merged by a union and multiplexed into two branches, one counting the single-passenger rides per taxi and one the rides with more than two passengers, and the branches are joined on \textsf{taxiID}. An exemplary how-much provenance question is:
considering all dataflow output tuples produced in time range $[t_s,t_e]$, how many trips contributed to them from each borough? 

%\vspace{-3mm}

How-much provenance has not been studied to date, although it has many applications.
%Although  is intuitive and useful, it has not been studied to date. 
In stream monitoring, a source whose contribution to a sink suddenly drops while the others persist indicates a broken or lagging feed.
%; the two-number answer above exposes this immediately, while inspecting individual trips would not scale.
In ETL pipelines, per-source contribution volumes support auditing and pipeline optimization.
In IoT and edge analytics, the contribution of each device (or route) identifies under- and over-represented parts of the fleet \cite{DBLP:conf/ndss/WangHBG18, DBLP:conf/cluster/RosendoMCSPVA23}. Quantities also give a stable basis for \textit{comparing} outputs produced at different times, which derive from entirely different source tuples \cite{zhou2011tap, DBLP:journals/pvldb/BhattacherjeeCH15}. 

\stitle{Existing provenance frameworks are inappropriate for how-much provenance.}
Fine-grained provenance frameworks can answer how-much provenance questions by back-tracing every output of interest (e.g., in $[t_s,t_e]$) to its contributing source records and grouping them by source. In a streaming dataflow, where an output may aggregate thousands of tuples and outputs are produced continuously, both the meta-data and this effort grow with the number of contributing records, although the answer is one value per source (e.g., 2 trips from Manhattan and 2 from Queens).
At the other extreme, coarse-grained lineage systems \cite{psallidas2023oneprovenance, jacques2025unified}
%only record which datasets feed which across an organization and they are inadequate for how-much provenance questions.
only record dependencies between entire datasets (e.g., tables or files), without quantifying how much each dataset contributes to a given output; hence, they cannot answer how-much provenance questions.

\begin{figure}[t]
  \centering
  \includegraphics[width=0.9\linewidth]{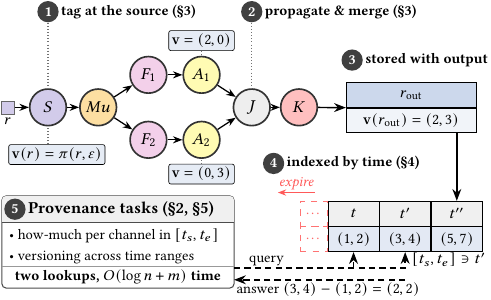} % TikZ source: figures/framework_v2.tex, drawn at column width (no scaling)
  \vspace{-2mm}
 \caption{Overview of CAPS  with the source-path channels $c_1=(S,P_1)$
and $c_2=(S,P_2)$, where $P_1$ and $P_2$ are the branches through $F_1$ and
$F_2$; vectors list the counts of $c_1$ and $c_2$, the count in the transient slot $(S,\varepsilon)$ moves to $c_1$ or $c_2$ at $\mathit{Mu}$ (\S\ref{sec:instr:path}), and $r_{\mathrm{out}}$ is the entry at $t''$ (notation in Table~\ref{tab:notation}).}% An input
%tuple is tagged at the source (\S\ref{sec:instr}); operators propagate and merge
%per-channel counts (\S\ref{sec:instr}); each output is delivered and stored with
%its annotation, which is indexed by time as prefix sums (\S\ref{sec:index}) and supports
%how-much and versioning tasks over arbitrary time ranges (\S\ref{sec:problem}, \S\ref{section:versioning}).}
  \label{fig:framework}
\end{figure}

\looseness=-1
\stitle{Challenges and Contributions.} Supporting how-much provenance in a streaming dataflow raises three challenges. First, a \textit{model} question: what should be counted and at which granularity,
%and temporal scope, 
so that the result is coarser than per-tuple provenance (for scalability) yet finer than table-level lineage (for utility)? Second, a \textit{cost} question: can the quantities be computed together with the dataflow, without materializing tuple-level meta-data at each operator and without post-processing? Third, a \textit{time} question: as outputs are produced continuously,
can we index their provenance
%meta-data
to answer questions at any time range efficiently? Figure \ref{fig:framework} overviews our approach, which addresses them with three contributions.

\looseness=-1
\textit{Contribution 1: Formalism of how-much provenance.} We define a how-much provenance model that is explicitly temporal, as streaming dataflows already organize computation and produce outputs around time. Contributions are counted per \textit{channel}, a unit of attribution declared before execution: a source, a predicate over its tuples (a \textit{virtual source}), or either of them refined by the processing path that a tuple follows (\textit{path-based provenance}). 
% We
% separate event, processing and derived time, and define what needs to be counted: 
We count contributions to a derivation, with multiplicity, rather than distinct tuples.

\looseness=-1
\textit{Contribution 2: An algebra for how-much provenance.} We show that, for streaming operators that do not merge equal records, the how-much provenance of an output is an image of its how-provenance~\cite{DBLP:conf/pods/GreenKT07} (with a window result jointly derived from its group, as in GeneaLog \cite{DBLP:journals/pc/Palyvos-Giannas19}) that forgets tuple identities but keeps their multiplicities per channel. We instrument each operator with a rule that maintains this image during processing as one counter per channel, so each output $r$ carries its how-much provenance over $m$ channels to the sink, where it is read without a provenance graph in $O(m)$ time, or in $O(m_r)$ time if only its $m_r$ non-zero counters are stored. 
These counters are within a constant factor of the worst-case optimum (Proposition~\ref{prop:lower}).
%Since $m\log_2(C+1)$ bits per output are necessary in the worst case when per-channel counts range up to $C$, $m$ counters of $\lceil\log_2(C+1)\rceil$ bits are optimal up to rounding. \name uses 64-bit counters for simplicity.}%\%bits are optimal up to rounding, and the 64-bit counters of \name within a constant factor.}
%\nikos{this statement is risky. suppose that you eventually have only $k$ non-zero counters. These counters together with the corresponding channel IDs require $O(k)$ space, which could be less than $O(m)$. A sparse vector representation of the image would fix this.}

\textit{Contribution 3: Temporal and versioning
  how-much provenance.}
%To support how-much provenance over arbitrary time ranges,
We design a temporal index that stores the provenance meta-data at the sinks as prefix sums and answers how-much provenance over arbitrary time ranges in logarithmic time. Since the outputs of a parallel dataflow reach a sink out of order, the index has two tiers: outputs wait until the watermark guarantees that no earlier output can arrive, and only then are appended to the prefix sums, so that answers are labeled final or provisional. The index adapts to settings where old meta-data are kept, expire, or are replaced by coarser summaries, and is checkpointed together with the dataflow.
We also define, and support via our index, \textit{versioning} queries which contrast the contribution of each channel across different time ranges.

\stitle{\name.}
We implemented our techniques in CAPS (Contribution-Aggregate Provenance for Streams) on Apache Flink. 
 % We evaluate our proposals on two real-world datasets (NYC taxi trips and Twitter/X) and the Nexmark benchmark.
We evaluate \name on real-world datasets (NYC taxi trips and Twitter/X) and the NEXMark benchmark against the fine-grained system GeneaLog~\cite{DBLP:journals/pc/Palyvos-Giannas19} and a baseline that propagates how-provenance polynomials (Green)~\cite{DBLP:conf/pods/GreenKT07}. \name adds little to the dataflow processing time,
% of 
% less than 5\% to the runtime of five of the six dataflows (11\% on the sixth), 
retains 2.2$\times$ to 26$\times$ less computed meta-data than GeneaLog, and, unlike Green, its performance is independent of the number of contributing tuples. On the tested dataflows, \name answers per-output queries faster than both competitors, and temporal queries by over four orders of magnitude at best, largely thanks to the prefix sums that its per-output counters allow (\S\ref{sec:exp-queries});
%It answers per-output queries 
%and temporal queries significantly faster than both competitors (more than four orders of magnitude); 
its answers remain exact under bounded disorder, parallelism, and failures.

\section{What Is Computed} \label{sec:problem}
In this section, we formally define our problem. Table \ref{tab:notation} summarizes the most frequent notation used throughout the paper.

\begin{table}[t]
\centering
%\vspace{-5mm}
\caption{Notation and terminology summary}
\vspace{-2ex}
\label{tab:notation}
\footnotesize
\begin{tabular}{|c|l|}
\hline
\textbf{Description} & \textbf{Notation} \\
\hline
\multicolumn{2}{|c|}{\textbf{Dataflow}} \\
\hline
Source, sink & $S$, $K$ \\
Map, Filter, Multiplex, Union, Aggregate, Join & $M$, $F$, $\mathit{Mu}$, $U$, $A$, $J$ \\
Join predicate, group key, agg.\ function & $\theta$, $\gamma$, $\alpha$ \\
Window size and advancement & $\mathit{WS}$ and $\mathit{WA}$ \\
\hline
\multicolumn{2}{|c|}{\textbf{Streams}} \\
\hline
Tuple, output tuple & $r$, $r_{\mathrm{out}}$ \\
Derived time (event time at a source) & $r.\mathit{Ts}$ \\
Watermark, out-of-orderness bound & $W$, $\delta$ \\
Query time range & $[t_s, t_e]$ \\
Number of retained sink outputs & $n$ \\
\hline
\multicolumn{2}{|c|}{\textbf{Provenance}} \\
\hline
How-much provenance & $HMP$ \\
Channels, number of channels (contributing to $r$) & $c_1,\dots,c_m$, $m$ ($m_r$) \\
Channel membership, annotation of $r$ & $\pi(r,p)$, $\mathbf{v}(r)\in\mathbb{N}^m$ \\
Path prefix,
empty prefix, branch relabeling & $p$, $\varepsilon$, $\mathbf{E}_b$ \\
Derivation of $r$, path-to-origin map & $\mathcal{D}(r)$, $\Gamma$ \\
%Contribution share, versioning & $\rho$; $\Delta HMP$, $\Delta\rho$ \\
\hline
\end{tabular}
\vspace{-1ex}
\end{table}

%\vspace{-3mm}
\subsection{Stream data processing}\label{sec:streams}
\looseness=-1
%We consider
A \textit{dataflow} (or workflow) takes input from one or more sources;
% e.g., IoT devices or Kafka pub/sub streams. Each
each source produces a potentially infinite stream of tuples.
%; tuples from the same source have a common schema.
% ; we use the terms tuple and record interchangeably. 
Each source tuple $r$ carries an event-time timestamp $r.\mathit{Ts}$ (either assigned by the source or extracted from a payload field).
%, and possibly other attributes $r.A_1, r.A_2,...$.
Sources ingest tuples into the dataflow, and sinks externalize the results.
Based on previous work \cite{DBLP:journals/pc/Palyvos-Giannas19, DBLP:journals/pvldb/Palyvos-Giannas22,DBLP:journals/pvldb/Palyvos-Giannas20,DBLP:journals/pacmmod/YamadaKSAM25}, we consider six operators: map ($M$), filter ($F$), multiplex ($\mathit{Mu}$), union ($U$), aggregate ($A$) and join ($J$), which we define over a simple data model.

\stitle{Data model.} We write a tuple, or \emph{record}, as $r=\rec{u}{\tau}$, where $u$ is its value (its attributes) and $\tau=r.\mathit{Ts}$ its timestamp. A stream is a bag (multiset) of records; for a source or operator $Q$, $\sem{Q}$ is the stream that $Q$ outputs. We define each operator by a bag comprehension $\bag{e\mid\dots}$, which, like a list comprehension without order, yields one element $e$ per binding of its generators and thus keeps duplicates. A map applies a function $f$ that returns one or more values, a filter a predicate $\varphi$, and a join a predicate $\theta$; an aggregate groups records by a key $\gamma$ with domain $\mathcal{K}$ and applies an aggregate function $\alpha$ (e.g., COUNT, AVG, MAX) to each group. Windowed operators use the instances $\mathcal{I}=\{[s,s+\mathit{WS})\mid s\in\mathit{WA}\cdot\mathbb{Z}\}$ of a window of size $\mathit{WS}$ and advancement $\mathit{WA}$, as in Flink:
\begin{align*}
\sem{M_f(Q)} &= \bag{\rec{u'}{\tau}\mid \rec{u}{\tau}\in\sem{Q},\ u'\in f(u)}\\
\sem{F_\varphi(Q)} &= \bag{\rec{u}{\tau}\mid \rec{u}{\tau}\in\sem{Q},\ \varphi(u)}\\
\sem{\mathit{Mu}(Q)}_b &= \sem{Q}\quad\text{for every branch } b\\
\sem{U(Q_1,\dots,Q_\ell)} &= \sem{Q_1}\uplus\dots\uplus\sem{Q_\ell}\\
\sem{A_{\gamma,\alpha}(Q)} &= \{\!\!\{\,\rec{(k,\alpha(G_{k,s}))}{s{+}\mathit{WS}{-}1}\mid [s,s{+}\mathit{WS})\in\mathcal{I},\\
&\hspace{6.5em} k\in\mathcal{K},\ G_{k,s}\neq\emptyset\,\}\!\!\}\\
\sem{J_\theta(L,R)} &= \{\!\!\{\,\rec{(u_L,u_R)}{\max(\tau_L,\tau_R)}\mid \rec{u_L}{\tau_L}\in\sem{L},\\
&\hspace{1.5em}\rec{u_R}{\tau_R}\in\sem{R},\ \theta(u_L,u_R),\ |\tau_L-\tau_R|\le\mathit{WS}\,\}\!\!\}
\end{align*}
\looseness=-1
where $G_{k,s}=\bag{\rec{u}{\tau}\in\sem{Q}\mid \gamma(u)=k,\ s\le\tau<s{+}\mathit{WS}}$ is the group of key $k$ in instance $[s,s{+}\mathit{WS})$. In words, a map, filter, multiplex or union keeps the timestamp of its input; an aggregate emits one record per instance and nonempty group, stamped with the last timestamp of the instance; and an \emph{interval join} (as in Flink) emits every pair of records that satisfy $\theta$ and are at most $\mathit{WS}$ apart, stamped with the later timestamp. A \emph{windowed join} instead requires $s\le\tau_L,\tau_R<s{+}\mathit{WS}$ for an instance $[s,s{+}\mathit{WS})\in\mathcal{I}$, and stamps the pair with $s{+}\mathit{WS}{-}1$. An instance \emph{fires}, i.e., emits its results, once the watermark passes its end (\S\ref{sec:time}); the timestamps of its results do not depend on when it fires. These rules give the event-time result of the dataflow, which the engine produces when no tuple is late (\S\ref{sec:time}).

Map, filter, multiplex and union are \emph{transporting} operators, deriving each output from exactly one input; aggregate and join are \emph{combining} operators, which derive each output from one or more inputs.
The dataflow branches only at multiplexes: every source, and every operator other than a multiplex, feeds exactly one operator or sink. A stream that feeds several operators is thus modeled by a multiplex, which leaves every output unchanged.

\subsection{Time semantics and ordering}\label{sec:time}
%We distinguish three notions of time. 
\textit{Event time} is the timestamp $r.\mathit{Ts}$ of a source tuple. \textit{Processing time} is the wall-clock time at which an operator processes a tuple; we use it only to report latency and throughput, but not to define or compute provenance. The \textit{derived time} of an operator output is the timestamp $r.\mathit{Ts}$ assigned by the rules of \S\ref{sec:streams}.
%transporting operators copy it, windowed operators use the largest timestamp $e-1$ of their window instance $[s,e)$, and interval joins the maximum of the two joined tuples. 
Provenance is defined and indexed exclusively by derived time; an output belongs to a query range $[t_s,t_e]$ iff $r.\mathit{Ts}\in[t_s,t_e]$.

\begin{assumption}[Bounded order]\label{ass:order}
Sources emit event-time watermarks~\cite{DBLP:journals/pvldb/AkidauBCCFLMMPS15,DBLP:journals/pvldb/AkidauBBCHLMMNW13} with maximum out-of-orderness threshold $\delta$: after observing event time $t$, a source asserts that no tuple with timestamp $< t-\delta$ will follow. A multi-input operator forwards the minimum of its input watermarks. Allowed lateness is zero: a tuple behind the watermark is not added to any window instance that the watermark has already passed, and is dropped by an interval join.%\emph{late} tuple %that reaches 
%a windowed or join operator
%a windowed operator or a join 
%behind the watermark 
%is  and 
%does not contribute to any output.
\end{assumption}

\begin{lemma}[Watermark safety]\label{lem:watermark}
Under Assumption~\ref{ass:order}, (i) the derived time of a record is at least the event time of every source tuple in its derivation; (ii) every window instance fires at most once, so outputs are never updated or retracted; and (iii) if every path from a source to a sink $K$ contains a windowed operator or a join, no output reaches $K$ behind the watermark of $K$.
\end{lemma}
% (i) can be proved by induction over the dataflow: transporting operators copy the timestamp, an instance $[s,e)$ holds only tuples with timestamps at most $e-1$, and an interval join takes the maximum timestamp. Regarding (ii),  an instance fires when the watermark reaches $e-1$; hence, a tuple of the instance that arrives later is late and is dropped. For (iii), let $W_O$ be the last watermark that a windowed operator or join $O$ has forwarded. An instance $[s,e)$ fires at the first watermark $W'\ge e-1$, so $e-1>W_O$, and its results precede $W'$ downstream. An interval-join output is emitted upon the arrival of a tuple that is not late, i.e., whose timestamp exceeds $W_O$, and its own timestamp is at least as large. Hence every output of $O$ is ahead of all watermarks that $O$ has forwarded. Transporting operators keep timestamps and the order of records and watermarks, and a multi-input operator forwards the minimum of its input watermarks, so the property holds at $K$.
% \end{proof}

% \nikos{the above proof will move to our e-appendix and will also be shown in the revision report.}

Provenance thus considers exactly the tuples that the dataflow admitted into its results, and once the watermark of a sink reaches $W$, all its outputs with $r.\mathit{Ts}\le W$ have arrived; \S\ref{sec:index} uses this to make temporal answers final. Part (iii) holds for all our dataflows; without its condition, a late tuple could reach a sink through transporting operators alone, and the index treats the resulting output as late (Algorithm~\ref{alg:twotier}). The outputs of a sink may still arrive out of order (e.g., from parallel upstream instances). Note that unbounded disorder and the retraction of window results are outside our scope.

%\vspace{-1mm}
\subsection{How-much provenance}\label{sec:def:howmuch}
We use the definition of contribution of GeneaLog~\cite{DBLP:journals/pc/Palyvos-Giannas19}, stated over the rules of \S\ref{sec:streams}.

\begin{definition}[Contribution]
\label{def:contribution}
An input record $r_{\mathrm{in}}$ of an operator $OP$ contributes to an output record $r_{\mathrm{out}}$ of $OP$ if $r_{\mathrm{in}}$ is one of the input records from which the rule of $OP$ produces $r_{\mathrm{out}}$, i.e., if:
\begin{itemize}
[noitemsep,topsep=2pt,parsep=0pt,partopsep=0pt,leftmargin=0.5cm]
\item $OP$ is a filter, union or multiplex and $r_{\mathrm{out}} = r_{\mathrm{in}}$;
\item $OP$ is a map and $r_{\mathrm{out}}$ is one of the records that the map produces from $r_{\mathrm{in}}$;
\item $OP$ is an aggregate and $r_{\mathrm{in}}\in G_{k,s}$, where $r_{\mathrm{out}}$ is the output of key $k$ in instance $[s,s{+}\mathit{WS})$;
\item $OP$ is a join and $r_{\mathrm{in}}$ is one of the two records of the pair that produces $r_{\mathrm{out}}$.
\end{itemize}
\end{definition}

\looseness=-1
\stitle{Channels.} How-much provenance is measured per \textit{channel}, a unit of attribution {\em declared before dataflow execution}. 
A channel has an \textit{origin}
and a \textit{granularity}.
The origin is either a source $S$ or a \textit{virtual source}, i.e., a predicate over the tuples of a source (e.g., the rides of one taxi stream that start in Manhattan).  Under an \textit{origin-only} channel (written \textit{-only} after the origin, e.g., source-only), all contributions of its origin are attributed together; under an \textit{origin-path} channel (written \textit{-path}), only those that reach the sink along a given path. A virtual source is not an operator of the dataflow: its predicate is evaluated when the source emits a tuple. Predicates of virtual sources may overlap, in which case a tuple belongs to several channels, and need not cover the source, in which case a tuple may belong to none. 

A \textit{path prefix} $p$ is the sequence of branch choices taken at the multiplexes traversed so far;
at a source, $p$ is the {\em empty} prefix $\varepsilon$.
% ($\varepsilon$ at a source). 
%\rapper{Holds in all our dataflows (each path's channel is hand-assigned as a distinct constant, e.g. TX1: channel = branch*2 + borough), but the code doesn't enforce it. Suggest: We require that branches are identified uniquely across the multiplexes of the dataflow and that every declared prefix is a prefix of a path that exists in it.}
Combining origin and granularity gives four channel types (source-only, source-path, virtual-source-only, virtual-source-path), which are four shapes of one \textit{membership map} $\pi\colon X\times\mathcal{P}\to\{0,1\}^m$, where $X$ is the set of source tuples, $\mathcal{P}$ the set of path prefixes, $m$ is the number of channels, and $\pi(r,p)[k]=1$ iff tuple $r$, used along prefix $p$, belongs to channel $c_k$. The declared prefixes of the -path channels of an origin are closed under prefixes (they include $\varepsilon$ and every prefix of a declared prefix), and a contribution along prefix $q$ belongs to the -path channel of its origin whose prefix is the longest declared prefix of $q$; thus every contribution of an origin belongs to exactly one of its -path channels. We require that branches are identified uniquely across the multiplexes of the dataflow and that every declared prefix is a prefix of a path that exists in it. Since the dataflow branches only at multiplexes (\S\ref{sec:streams}), different routes from a source then have different prefixes. A channel whose prefix is extended on every branch of the next multiplex (e.g., $(S,\varepsilon)$ in Figure~\ref{fig:framework}) is \emph{transient}: $\pi$ and the annotations of \S\ref{sec:instr} keep a slot for it beyond the $m$ reported ones, which rule (X) empties at that multiplex, so it receives no contribution at any sink, and we neither report it nor count it in $m$.
We call how-much provenance over -path channels \textit{path-based}. It answers questions that -only channels cannot: which branches support an output whose values come from different sub-pipelines, where in the pipeline an anomalous output originates, and which share of its support passes through each branch. Path channels must be declared up front: -path counts can be coarsened to -only counts, but not conversely (Proposition~\ref{prop:coarsening}).
%Branches are identified uniquely across the multiplexes of the dataflow, and every declared prefix is a prefix of a path that exists in it.
The declared channels $c_1,\dots,c_m$ remain static throughout dataflow processing, because $m$ fixes the width of every annotation and the layout of the index.
%and defined before provenance tracking.
% : $m$ fixes the width of every annotation and the layout of the index, so changing channels requires a new job. 
% $m$ is not bounded by the definition, but it is charged by the cost model (\S\ref{sec:instr:analysis}); in particular, path channels are drawn from the declared set, so their number is $m$ and not the (possibly exponential) number of paths of the dataflow. For example, the dataflow of Figure~\ref{fig:intro} may read a single taxi stream and define the Manhattan ($S_1$) and Queens ($S_2$) channels by predicates on the pickup borough; three of our six workflows (\S\ref{sec:exps}) use such virtual-source channels.

For example, in Figure~\ref{fig:intro}, $S_1$ and $S_2$ are source-only channels; pairing them with the two branches of $\mathit{Mu}$ gives four source-path channels, e.g., for the 1-passenger trips from Manhattan ($S_1$, via $F_1$).

\stitle{Derivations.} The \textit{derivation} $\mathcal{D}(r)$ of a record $r$ lists the source tuples that contribute to $r$, transitively by Definition~\ref{def:contribution}, once per contribution and each with the path prefix along which it reached $r$. Formally, it is the multiset of (source tuple, prefix) pairs defined as follows: for a source tuple $r$, $\mathcal{D}(r)=\{(r,\varepsilon)\}$; for the output of a transporting operator, $\mathcal{D}(r_{\mathrm{out}})=\mathcal{D}(r_{\mathrm{in}})$, except that branch $b$ of a multiplex replaces every $(r,p)$ by $(r,p\cdot b)$; for the output of a combining operator, $\mathcal{D}(r_{\mathrm{out}})$ is the multiset union of the derivations of its contributing inputs (Definition~\ref{def:contribution}).

\begin{definition}
\label{def:howmuch2}
{\bf (How-much provenance)} Given a sink $K$, an output $r_{\mathrm{out}}$ at $K$ and a channel $c_k$, the how-much provenance (HMP) of $r_{\mathrm{out}}$ with respect to $c_k$ is the number of contributions of $c_k$ to $r_{\mathrm{out}}$, counted with multiplicity:
\[HMP(c_k\leadsto r_{\mathrm{out}})=\mathbf{v}(r_{\mathrm{out}})[k],\quad \mathbf{v}(r_{\mathrm{out}})=\textstyle\sum_{(r,p)\in \mathcal{D}(r_{\mathrm{out}})}\pi(r,p).\]
Given a time range $[t_s,t_e]$,
\[HMP(c_k\leadsto K,[t_s,t_e])=\textstyle\sum_{r_{\mathrm{out}}\in K,\ r_{\mathrm{out}}.\mathit{Ts}\in[t_s,t_e]}\mathbf{v}(r_{\mathrm{out}})[k].\]
\end{definition}
\looseness=-1
\noindent
Vector $\mathbf{v}(r)\in\mathbb{N}^m$ is the annotation that \name carries with $r$ (Theorem~\ref{thm:correct}); it counts the contributions of each channel to $r$. For a source-only channel, we write its source instead of $c_k$, as in $HMP(S_1\leadsto r_{\mathrm{out}})$, and for a -path channel, its (origin, prefix) pair, as in $HMP((S_1,p)\leadsto r_{\mathrm{out}})$. How-much provenance thus counts \textit{contributions}, i.e., occurrences in a derivation, not distinct tuples. A tuple that reaches an output along two branches contributes twice (to the same -path channel if both branches resolve to the same declared prefix), and a tuple that a map expands into several tuples contributes once per expansion. Under sliding windows, a tuple belongs to several window instances and is counted once in each corresponding output. %while 
A temporal query counts (contribution, output) incidences: it measures the support of the outputs reported in $[t_s,t_e]$, not a number of distinct tuples.%
\footnote{Counting distinct tuples would require their identities and therefore meta-data that grow with the number of contributing tuples.} 
When channels overlap, the total $\sum_k \mathbf{v}(r)[k]$ counts channel participations rather than tuples; a tuple count requires disjoint predicates, e.g., by a static priority order.

\stitle{Problem.} Given a dataflow and its declared channels, (i) compute, while the dataflow runs, the annotation $\mathbf{v}(r)$ of every sink output $r$, with meta-data whose size per record does not depend on the number of contributing tuples (\S\ref{sec:instr}); and (ii) answer temporal (Definition~\ref{def:howmuch2}) and versioning (\S\ref{section:versioning}) queries exactly over any range of retained outputs, in time logarithmic in their number, and label each answer final once no later output can change it (\S\ref{sec:index}).

%\vspace{-2mm}
\section{The Algebra of How-Much Provenance}\label{sec:instr}

We now discuss how
operators
in our \name framework
produce and propagate concise meta-data that are sufficient for answering how-much provenance queries.

%-much provenance efficiently in our \name framework, by having operators produce and propagate concise meta-data that are sufficient for answering how-much provenance queries.

\subsection{Annotation domain and operator rules}
\label{sec:instr:howmuch}
Every record $r$ carries an annotation $\mathbf{v}(r)\in\mathbb{N}^m$ (\S\ref{sec:def:howmuch}). Operators combine annotations by component-wise addition, so annotations form the monoid
\[\mathcal{M}_{\mathrm{CAPS}}=(\mathbb{N}^m,+,\mathbf{0}),\]
\looseness=-1
whose identity is the zero vector. Its addition is not idempotent, which is what makes ``how much'' measurable: replacing $(\mathbb{N},+,0)$ by $(\{0,1\},\vee,0)$ would only record which channels contributed. It has no inverses either, since no operator removes a contribution from a record already produced. Each operator applies one of five rules:
\begin{itemize}[noitemsep,topsep=2pt,parsep=0pt,partopsep=0pt,leftmargin=0.5cm]
\item {\textbf{(C) Creation.}} A source emits each tuple $r$ with $\mathbf{v}(r)=\pi(r,\varepsilon)$, a vector with a 1 for every channel that $r$ belongs to.
%evaluating the predicate of each virtual source on $r$; no other rule depends on virtual sources.
\item {\textbf{(T) Transport.}} Map, filter and union copy the annotation of the input to every output.
\item {\textbf{(X) Multiplex.}} Under -only channels, the multiplex copies the annotation; under -path channels, branch $b$ emits $\mathbf{E}_b\mathbf{v}$, where the static $0/1$ matrix $\mathbf{E}_b$ moves the count of each channel of prefix $p$ to the channel of prefix $p\cdot b$ if $p\cdot b$ is declared, and leaves it in place otherwise.
\item {\textbf{(J) Join.}} The output annotation is the sum of the annotations of the two joined tuples.
\item {\textbf{(A) Aggregate.}} The output of a group in a window instance carries the sum of the annotations of the tuples of that group.
\end{itemize}
The sink reads $\mathbf{v}(r)$ (or its total $\sum_k\mathbf{v}(r)[k]$) from the output. %Only rules (C) and (X) depend on the channel type, so one implementation covers all four.
The channel type only determines the map $\pi$ in rule (C) and the matrices $\mathbf{E}_b$ in rule (X), so one implementation covers all four types.

\begin{theorem}\label{thm:correct}
For every record $r_{\mathrm{out}}$ produced by any operator and every channel type, the annotation computed by rules (C), (T), (X), (J), (A) equals $\sum_{(r,p)\in \mathcal{D}(r_{\mathrm{out}})}\pi(r,p)$; hence the sink reads exactly $HMP(c_k\leadsto r_{\mathrm{out}})$ (Definition~\ref{def:howmuch2}).
\end{theorem}
\begin{proof}[Proof sketch]
The proof follows by structural induction over the dataflow: (C) and (T) mirror the definition of $\mathcal{D}$, (X) mirrors it because $\mathbf{E}_b$ is linear and, since the dataflow branches only at multiplexes, maps $\pi(r,p)$ to $\pi(r,p\cdot b)$ for every $(r,p)$ in the derivation of a record that reaches branch $b$, and (J) and (A) do because the sum over a multiset union of derivations is the sum of the sums over its parts. At a sink, the transient slots are empty (\S\ref{sec:def:howmuch}).
\end{proof}
% \begin{proof}
% By structural induction over the dataflow. For a source tuple $r$, $D(r)=\{(r,\varepsilon)\}$ and (C) emits $\pi(r,\varepsilon)$. A transporting operator leaves both $D$ and the annotation unchanged. On branch $b$ of a multiplex, $D$ replaces $(r,p)$ by $(r,p\cdot b)$, and $\pi(r,p\cdot b)=\mathbf{E}_b\pi(r,p)$ by the definition of $\mathbf{E}_b$; by linearity, $\mathbf{E}_b\sum\pi(r,p)=\sum\pi(r,p\cdot b)$. A combining operator takes the multiset union of its inputs' derivations, and the sum over a multiset union is the sum of the sums, which is rules (J) and (A).
% \end{proof}

Theorem~\ref{thm:correct} does not depend on the aggregate function: the annotation of a window result counts the \emph{participation} of each channel in the window's multiset, which is the same for COUNT, SUM, AVG, MIN, and MAX. It does not count \emph{influence}, i.e., the tuples that determine the value (one tuple for a MAX). Participation is the right default because it is compositional, whereas end-to-end influence is not: whether removing the maximum of a window changes a sink output depends on downstream operators, e.g., on whether the second largest value passes a filter on $\alpha$. A local notion, the tuples that determine each window's value (e.g., the arg-max for MAX), can be counted in the same monoid by restricting rule (A) to them, which we leave to future work.

\vspace{-1mm}
\begin{proposition}[Order independence]\label{prop:order}
The annotation of an output depends only on its derivation. It does not depend on the order in which an operator receives its inputs, on how the engine parallelizes an operator, or on how the two inputs of a join interleave.
\end{proposition}
% \begin{proof}
% By Theorem~\ref{thm:correct}, $\mathbf{v}(r_{\mathrm{out}})=\sum_{(r,p)\in D(r_{\mathrm{out}})}\pi(r,p)$, and rules (J) and (A) compute this sum with an addition that is commutative and associative, so every order and every grouping of its terms give the same vector.
% \end{proof}
\looseness=-1
Arrival order can still decide which tuples are late (Assumption~\ref{ass:order}) and thus which derivations they enter. %enter no derivation. 
When no tuple is late, derivations are fixed by event time alone, since a windowed operator fires only once the watermark ensures that its instance is complete.

\vspace{-1mm}
\begin{proposition}[Granularity coarsening]\label{prop:coarsening}
  \looseness=-1
Let $\Gamma$ be the $0/1$ matrix that maps every -path channel to the -only channel of its origin. Then $\Gamma\mathbf{E}_b=\Gamma$ for every branch $b$; for every output $r_{\mathrm{out}}$, $\Gamma\mathbf{v}(r_{\mathrm{out}})$ under a -path channel equals $\mathbf{v}(r_{\mathrm{out}})$ under the corresponding -only channel.
\end{proposition}
\vspace{-1mm}

% \begin{proof}
% $\mathbf{E}_b$ moves every count to a channel of the same origin, so $\Gamma\mathbf{E}_b=\Gamma$. Every contribution of an origin belongs to exactly one of its -path channels (\S\ref{sec:def:howmuch}), so $\Gamma\pi(r,p)=\pi'(r,p)$, where $\pi'$ is the membership map of the -only channels. Channels do not change derivations, so by Theorem~\ref{thm:correct} and linearity, $\Gamma\mathbf{v}(r_{\mathrm{out}})=\sum_{(r,p)\in D(r_{\mathrm{out}})}\pi'(r,p)$, the annotation of $r_{\mathrm{out}}$ under $\pi'$.
% \end{proof}
Meta-data for origin-path channels thus answer origin-only questions, but not conversely.

\vspace{-1mm}
\begin{example}\label{ex:instr}
%  We illustrate the operator instrumentation on
Consider the dataflow of Figure~\ref{fig:intro} with the two source-only channels $(S_1,S_2)$.
% the figure writes the vector $(1,2)$ as $\{(S_1,1),(S_2,2)\}$. 
Within one window, a taxi completes four trips: $r_1$ (one passenger) and $r_2$ (four passengers) are ingested by the Manhattan source $S_1$ and carry $(1,0)$, while $r_3$ and $r_4$ (both with more than two passengers) are ingested by the Queens source $S_2$ and carry $(0,1)$. The multiplex $\mathit{Mu}$ copies each annotation to both branches. In the upper branch, filter $F_1$ keeps only $r_1$, and the windowed aggregate $A_1$ emits the count $\alpha=1$ with annotation $(1,0)$; in the lower branch, $F_3$ keeps $r_2$, $r_3$ and $r_4$, and $A_2$ emits $\alpha=3$ with $(1,2)$. The filters $F_2$ ($\alpha=1$) and $F_4$ ($\alpha\geq 2$) transport these annotations, and the join $J$ adds them, so the output delivered at $K$ carries $\mathbf{v}=(2,2)$: two contributions from each borough, without reconstructing a provenance graph.
\end{example}

% SPACE: the former Figure 3 (figures/instrhowmuch.pdf) redrew Figure 1 with the
% annotations; Example 2 lists all of them, so the figure was removed. Optionally
% annotate Figure 1 with the vectors instead (see the TODO in introduction.tex).
% \begin{figure}[ht]
%     \centering
%     \vspace{-5mm}
% \includegraphics[width=1.04\columnwidth]{figures/instrhowmuch.pdf}
% \vspace{-8mm}
% \caption{How-much provenance instrumentation example.}
% \label{fig:instr:howmuch}
% \end{figure}

\subsection{Path-based how-much provenance}
\label{sec:instr:path}
\looseness=-1
Path-based provenance only changes rules (C) and (X). Since the dataflow is fixed before execution, path identifiers are static: the declared (origin $o$, path prefix $p$) pairs are enumerated once into slots, the transient ones after slot $m$.
%, 
%so their number is $m$ and not the number of DAG paths. 
$\mathbf{E}_b$ is a precomputed index array that maps the slot of $(o,p)$ to the slot of $(o,p\cdot b)$, or to itself if $(o,p\cdot b)$ is not declared (\S\ref{sec:def:howmuch}), applied as a scatter in $O(m)$ time. Within a branch the prefix does not change, so no per-tuple path computation happens between two multiplexes; where all operators between a source and a multiplex are transporting, the record still carries $\pi(r,\varepsilon)$, which is recomputed from the tuple, so its transient slots $(o,\varepsilon)$ need no array position, and $\mathbf{E}_b$ moves them to the branch slots; the only cost is the wider annotation (\S\ref{sec:exp-queries}). When branches recombine at a join, their annotations are added in the common $m$-dimensional space, in which the branches occupy disjoint slots. A union, which emits one output per input, adds nothing.

\begin{figure}[ht]
    \centering
\includegraphics[width=0.9\linewidth]{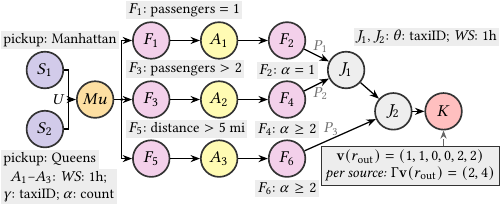} % TikZ source: figures/pathbased_v2.tex, drawn at column width (no scaling)
\vspace{-3mm}
\caption{Path-based provenance instrumentation. The output annotation is a vector over the source-path channels $(S_1,P_1)$, $(S_1,P_2)$, $(S_1,P_3)$, $(S_2,P_1)$, $(S_2,P_2)$, $(S_2,P_3)$, in this order; $\Gamma$ (Prop.~\ref{prop:coarsening}) coarsens it to the source-only channels $(S_1,S_2)$.}
\label{fig:instr:path}
\end{figure}

\begin{example}\label{ex:path}
  \looseness=-1
 In the dataflow of Figure \ref{fig:instr:path}, let $r_{\mathrm{out}}$ be the output tuple emitted at $K$ for a taxi
 and suppose that four trips of the taxi contribute to it: one 1-passenger ride picked up in Manhattan, and three rides with more than two passengers (one from Manhattan and two from Queens); only the two Queens trips are longer than 5 miles. The source-only how-much provenance of $r_{\mathrm{out}}$ is $HMP(S_1 \leadsto r_{\mathrm{out}})=2$ and $HMP(S_2 \leadsto r_{\mathrm{out}}) = 4$: each of the two long, crowded Queens trips contributes twice, once for each route it follows to the sink (Definition~\ref{def:howmuch2} counts contributions, not tuples). Moreover, the per-source counts do not reveal how the individual branches support the output. Path-based provenance instead reports, for the declared prefixes $P_1$, $P_2$, $P_3$ (one per branch of $\mathit{Mu}$), $HMP((S_1,P_1) \leadsto r_{\mathrm{out}}) = 1$,
$HMP((S_1,P_2) \leadsto r_{\mathrm{out}}) = 1$,
$HMP((S_2,P_2) \leadsto r_{\mathrm{out}}) = 2$, and
$HMP((S_2,P_3) \leadsto r_{\mathrm{out}}) = 2$.%tell how much support would disappear without that branch.}
\end{example}

\looseness=-1
\stitle{Relation to provenance semirings.}\label{sec:semirings}
How-much provenance is how-provenance~\cite{DBLP:conf/pods/GreenKT07} with the identities of the contributing tuples forgotten but their multiplicities kept. To see this, annotate each source tuple $r$, used along prefix $p$, with a variable $\hat{x}_{(r,p)}$ of $\hat{X}=X\times\mathcal{P}$, let branch $b$ of a multiplex rename $\hat{x}_{(r,p)}$ to $\hat{x}_{(r,p\cdot b)}$, and let joins and aggregates multiply the annotations of their inputs (as in GeneaLog, a window result is jointly derived from its group, unlike the semimodules of~\cite{DBLP:conf/pods/AmsterdamerDT11}). No operator of \S\ref{sec:streams} merges equal records: a union emits one output per input, and no operator eliminates duplicates. Every record $r$ thus carries a single monomial $\mathrm{Prov}(r)=\prod_i\hat{x}_i^{d_i}$, where $d_i$ is the multiplicity of $\hat{x}_i$ in $\mathcal{D}(r)$, and by Theorem~\ref{thm:correct}, $\mathbf{v}(r)=\sum_i d_i\,\pi(\hat{x}_i)$ is its image under the monoid homomorphism $h_\pi$ into $\mathcal{M}_{\mathrm{CAPS}}$ that maps each $\hat{x}$ to $\pi(\hat{x})$; the addition of $\mathbb{N}[\hat{X}]$ is never used. To compare with the provenance semirings obtained from $\mathbb{N}[\hat{X}]$ by homomorphisms~\cite{DBLP:conf/pods/GreenKT07}, we extend $h_\pi$ to the $m$-fold max-plus semiring $\big((\mathbb{N}\cup\{-\infty\})^m,\max,+\big)$: it then factors through $\mathbb{B}[\hat{X}]$, but not through $\mathrm{Trio}(\hat{X})$, $\mathrm{Why}(\hat{X})$ or $\mathrm{PosBool}(\hat{X})$, which drop exponents, i.e., how often a tuple is used. An operator that merged equal records, as union and projection do over annotated relations, would give a record a sum of monomials (alternative derivations), which $\max$ would collapse, whereas renaming each $\hat{x}$ to $\prod_k y_k^{\pi(\hat{x})[k]}$ over channel variables $y_k$ keeps one count vector, the exponents, per derivation; \name does not support such operators. Joint derivation is also needed: if a group carried the sum of its members' annotations, aggregating the join outputs $xz$ and $yz$ and joining the group $\{x,y\}$ with $z$ would both yield $(x+y)z=xz+yz$, although $z$ contributes twice to the first and once to the second. Our Green baseline (\S\ref{sec:exps}) retains $\mathrm{Prov}(r)$ and applies $h_\pi$ at query time, at a cost that grows with the contributing tuples.

\subsection{Analysis}\label{sec:instr:analysis}
\looseness=-1
Each operator spends $O(m)$ time per tuple it receives or emits to copy, relabel, or add annotations, and each record carries $O(m)$ meta-data. Reading how-much provenance from an output costs $O(m)$ for all $m$ channels;
unlike the cost of fine-grained or polynomial provenance, it does not depend on the number of contributing tuples. An aggregate keeps one annotation of $8m$ bytes per open (key, window pane), and a join one per buffered tuple, except for source tuples, whose 0/1 annotations are recomputed rather than stored. The live meta-data are thus bounded by the window state and do not grow with the length of the stream. Retaining the annotations of $n$ sink outputs for temporal queries costs $O(nm)$ space (\S\ref{sec:index}). For an output $r$ derived by only $m_r$ of the $m$ channels ($m_r\ll m$), a sparse annotation that stores only the non-zero counters as (channel, count) pairs reduces the cost to $O(m_r)$. Let $C$ be the largest per-channel count of an output; if every count vector up to $C$ can occur, counters of $\lceil\log_2(C+1)\rceil$ bits are optimal up to rounding, and the 64-bit counters of \name exceed them by the factor $64/\lceil\log_2(C+1)\rceil$:
\begin{proposition}[Meta-data size]\label{prop:lower}
(i) If every vector of $\{0,\dots,C\}^m$ can be the annotation of an output, every scheme that reads $\mathbf{v}(r)$ from the annotation of $r$ alone needs $\lceil m\log_2(C+1)\rceil$ bits per output in the worst case. (ii) For every output $r$ and channel $c_k$, $\mathbf{v}(r)[k]\le|\mathcal{D}(r)|$, which is at most the largest product, over the source-to-sink paths, of a factor~2 per join and of the largest group size of every aggregate on the path.
\end{proposition}
By (ii), $C$ is finite for windowed dataflows, since group sizes are bounded by the window length and the peak input rate; in our workloads (\S\ref{sec:exp-setup}), $C$ is at most $1{,}659$ (\textsf{TX2}).

\vspace{-1mm}
\section{Temporal How-Much Provenance} \label{sec:index}

\emph{Temporal} how-much provenance (Definition~\ref{def:howmuch2} with a time range) aggregates the annotations of all outputs of a sink $K$ with derived time in $[t_s,t_e]$.
% , assuming that the sink has retained them. 
We present an index that answers such queries in logarithmic time in the number $n$ of retained outputs, for outputs that arrive in timestamp order (\S\ref{sec:index:noexp}--\S\ref{sec:index:summarize}), and then show how to generalize it for out-of-order outputs (\S\ref{sec:indexing}).

\vspace{-1mm}
\subsection{Unbounded history}\label{sec:index:noexp}
\looseness=-1
%In this subsection, we assume that the outputs reach the index in timestamp order; \S\ref{sec:indexing} removes this assumption.
Assuming ordered outputs by derived time, the straightforward solution is to perform two binary searches, one for $t_s$ and one for $t_e$ to find the first and the last produced tuple at sink $K$ whose timestamps are inside $[t_s,t_e]$, and then scan and aggregate these tuples. If $n$ is the number of records produced so far at $K$, the cost is $O(\log n)$ for the two searches plus $O(m)$ per scanned record.
%output records at $K_i$ produced during  $[t_s,t_e]$.

\begin{figure}[ht]
    \centering
\vspace{-2mm}
\includegraphics[width=0.9\linewidth]{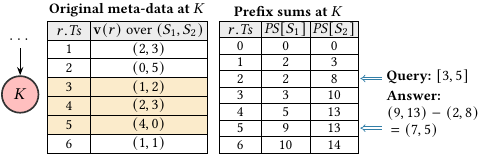} % TikZ source: figures/prefixsums_v3.tex, drawn at column width (no scaling)
\vspace{-3mm}
\caption{Temporal how-much provenance using prefix sums. In Figures~\ref{fig:prefixsum}--\ref{fig:index},  meta-data are one count per $S_k$ source, and column $PS[S_k]$ is the prefix sum of all $S_k$ counts up to $r.\mathit{Ts}$.}
\label{fig:prefixsum}
\end{figure}

The cost can be reduced to $O(\log n+m)$ with no space overhead if we replace the original meta-data of each output tuple by a prefix sum per channel, which aggregates the how-much provenance of all produced tuples up to it. To obtain the result of a time-range how-much provenance query, we simply have to compute
the channel-wise $PS_{l}-PS_{f}$ (in $\mathbb{Z}^m$, the group completion of $\mathcal{M}_{\mathrm{CAPS}}$), where
$PS_{l}$ are the prefix sums
for the last record in $[t_s,t_e]$ and $PS_{f}$ are the prefix sums of the record preceding the first record in $[t_s,t_e]$.
Figure \ref{fig:prefixsum} shows an example of a sink $K$, where six output tuples are produced at timestamps 1 to 6 and the time-ordered prefix sums of their meta-data. 
For a time-range query $[3,5]$, instead of scanning the shaded part of the table to compute the answer $(7,5)$, we can channel-wise subtract the prefix-sum values for records 5 (last record in range $[3,5]$) and 2 (last record before the range).
% The straightforward approach would simply keep the how-much provenance meta-data for each tuple as they are produced by our operator instrumentation and propagation approach (see \S\ref{sec:instr:howmuch}), shown in the original meta-data table.
% However, for a timerange query $[3,5]$ this approach would have to scan the shaded part of the table and aggregate the provenance from each source to compute answer $\{(S_1,7), (S_2,5)\}$. The suggested prefix-sum based approach replaces the original table by the table on the right of the figure, which accumulates for each tuple the how-much provenance from each source.
% The same query can now be computed by source-wise subtracting the prefix-sum values for records 5 (last record in time-window $[3,5]$) and 2 (last record not in time-window $[3,5]$). This gives us the same result $\{(S_1,9-2), (S_2,13-8)\}$ as the naive approach. 
% Both approaches have to perform two binary searches to find the positions in the tables, but the prefix-sum solution only needs to apply a subtraction from thereon, clearly prevailing over the straightforward method.

\vspace{-2mm}
\subsection{Bounded history}\label{sec:index:exp}
If temporal provenance is limited to recent outputs, sinks keep only a time horizon in the past (e.g., the last day). Binary searches and scans work even when old data are missing, and the prefix sums only need the cumulative meta-data of the last dumped record. For instance, if the first four records in Figure~\ref{fig:prefixsum} are deleted, we keep the prefix sums of the last two records and of record 4, to support queries where $t_s\ge 5$ (Figure~\ref{fig:index}(b)).
Such updates can be applied for both rolling window and tumbling window expiration.

\vspace{-1mm}
\subsection{Summarized history}
\label{sec:index:summarize}
\begin{figure}[ht]
    \centering
\includegraphics[width=0.9\linewidth]{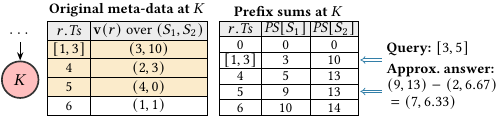} % TikZ source: figures/prefixC_v3.tex, drawn at column width (no scaling)
\vspace{-4mm}
\caption{Coarse time-range meta-data and prefix sums.}
\label{fig:prefixc}
\end{figure}

To keep querying expired outputs at a coarser time granularity, the exact meta-data (original or prefix sums) of a batch of expired records are aggregated, and their timestamps are replaced by a time range.
For example, in Figure~\ref{fig:prefixc} the outputs of Figure~\ref{fig:prefixsum} in $[1,3]$ have been aggregated into one row. Query $[3,5]$ covers one third of that row, so the prefix sums at timestamp 2 are estimated as $2/3$ of its sums, $(2,6.67)$, and subtracted from the exact prefix sums at $t_e=5$, $(9,13)$, giving the estimate $(7,6.33)$.

\stitle{Accuracy.} Each summary bucket $b$ stores, per channel, the exact sum $s_b$ of the annotations of the outputs it replaces, and a bucket that the query range covers only partially is estimated as $s_b$ times the covered fraction of its time span.
\begin{proposition}[Summarization error]\label{prop:sumerror}
Per channel, the error of a temporal query is at most $s_{b_s}+s_{b_e}$, where $b_s$ and $b_e$ are the buckets that contain the ends of its range, and zero if both ends fall on bucket boundaries or in the exact region.
\end{proposition}
% \begin{proof}
% Whole buckets are summed exactly. For a partial bucket, the true contribution lies in $[0,s_b]$, so the error of $f\cdot s_b$ is at most $\max(f,1-f)\,s_b\le s_b$. Only the buckets at the two ends of the range can be partial.
% \end{proof} 
%Wider buckets therefore save space at the cost of larger worst-case errors; the error is small when the outputs are spread uniformly within each bucket (\S\ref{sec:exp-summarize}).}

\vspace{-2mm}
\vspace{-2mm}

\vspace{-2mm}
\subsection{Index structure and out-of-order outputs}\label{sec:indexing}

\begin{figure}[ht]
    \centering
\begin{tabular}{@{}ccc@{}}
    % panels reordered to follow \S5.1--\S5.3 (was: i1, i2, i3 = Never expire, Summaries, Non-expired)
    \includegraphics[width=0.44\columnwidth]{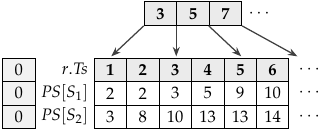}  & \includegraphics[width=0.24\columnwidth]{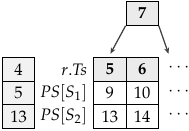} &\includegraphics[width=0.24\columnwidth]{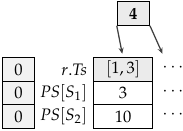}\\
     (a) Unbounded& (b) Bounded & (c) Summarized
\end{tabular}
\vspace{-4mm}
   \caption{Indexing  for temporal how-much provenance. }
\label{fig:index}
\end{figure}

The index of a sink stores the timestamps $r.\mathit{Ts}$ of its outputs in one array and the per-channel prefix sums in separate arrays (the leading zeros are implicit), with a sparse append-only B-tree on the $\mathit{Ts}$ array whose levels are contiguous arrays; it locates the query bounds faster than binary search (Figure~\ref{fig:index}(a)). Under expiry, entries (and separators whose node empties) are deleted from the front of each array, while new ones are appended at its end, so every array is a circular buffer (Figure~\ref{fig:index}(b)); %under summarization, the removed meta-data are summarized and appended to a second append-only B-tree (Figure~\ref{fig:index}(b)).}
under summarization, the removed meta-data are folded, whole buckets at a time, into a second append-only B-tree with one prefix sum row per bucket (Figure~\ref{fig:index}(c)). 
Expiry and folding cost amortized $O(m)$ per output, since every output leaves the index once and has $m$ prefix sums.
%\todo{state the cost of an expiry call and of folding, e.g., amortized $O(1)$ and $O(m)$ per expired output (R2.O2)}}

\stitle{Out-of-order outputs.} The outputs of a sink may arrive out of timestamp order, e.g., from parallel upstream instances, while the prefix-sum array admits appends in timestamp order only. Under Assumption~\ref{ass:order}, no output arrives behind the sink's watermark $W$ (Lemma~\ref{lem:watermark}(iii)), so an output with $r.\mathit{Ts}\le W$ can no longer be preceded by a later arrival. Our index then becomes two-tier (Algorithm~\ref{alg:twotier}). Tier~2 is the append-only prefix-sum array with its sparse B-tree. Tier~1 holds the outputs with $r.\mathit{Ts}>W$: those that arrive in timestamp order are appended to a sorted list $L$ with prefix sums, and the others are inserted into a red-black tree $T$ keyed by $r.\mathit{Ts}$, whose nodes keep the per-channel sums of their subtree. When the watermark advances, the outputs it passes migrate to Tier~2. A query with $t_e\le W$ is answered by Tier~2 alone and is \emph{final}; otherwise, the Tier-1 range sum is added and the answer is \emph{provisional}. Let $B$ be the number of outputs in Tier~1. An insertion costs $O(m)$ in the list and $O(m\log B)$ in the tree; a migration costs $O(m)$ per migrated output plus $O(m\log B)$ to split the tree; a final query costs $O(\log n+m)$, and a provisional one $O(\log n+m\log B)$. 

Let $g$ be the largest gap between two consecutive watermarks \emph{observed} at the sink and $\sigma$ the spread of the watermarks across its upstream instances, both in processing time. Under load, $g$ exceeds the configured watermark period, since the timer that emits periodic watermarks fires late (\S\ref{sec:exp-disorder}). A window result is emitted just before the watermark that passes it (\S\ref{sec:streams}), so it becomes final within $g+\sigma$ plus the processing latency after it reaches the sink, and $B$ is at most the number of outputs the sink receives within $g+\sigma$, i.e., $(g+\sigma)$ times its peak output rate. An interval-join output must in addition wait until the sources have advanced by the maximum out-of-orderness
$\delta$ in event time beyond it. 
With a parallel sink, each of its parallel instances (subtasks) keeps its own index, and a query on $K$ sums their answers channel-wise, which is exact since every output is indexed by exactly one instance. The answer is final iff $t_e$ is at most the minimum watermark of all instances. In Algorithm~\ref{alg:twotier}, $PS(t)$ denotes the prefix sums of the last Tier-2 output with timestamp at most $t$, and $t_s^-$ the instant just before $t_s$.

\begin{algorithm}[t]
%\color{blue}
\caption{Two-tier index of a sink}\label{alg:twotier}
\small
\scriptsize
\begin{algorithmic}[1]
\Procedure{Insert}{$r$}
  \If{$r.\mathit{Ts}\le W$} \Comment{late; impossible under Lemma~\ref{lem:watermark}(iii)}
     \State count $r$ as late; \Return
  \ElsIf{$L$ is empty or $r.\mathit{Ts}\ge$ last timestamp of $L$}
     \State append $(r.\mathit{Ts},\ \mathit{prefix}(L)+\mathbf{v}(r))$ to $L$ \Comment{$O(m)$}
  \Else
     \State insert $(r.\mathit{Ts},\mathbf{v}(r))$ into $T$; update subtree sums \Comment{$O(m\log B)$}
  \EndIf
\EndProcedure
\Procedure{OnWatermark}{$W'$}
  \State $T_{\le}\gets$ split $T$ at $W'$; $L_{\le}\gets$ prefix of $L$ up to $W'$
  \For{each $(ts,\mathbf{v})$ of $\mathit{merge}(L_{\le},T_{\le})$ in $ts$ order}
     \State append $(ts,\ PS_{last}+\mathbf{v})$ to Tier~2 \Comment{amortized $O(m)$}
  \EndFor
  \State $W\gets W'$
\EndProcedure
\Function{Query}{$t_s,t_e$}
  \State $\mathbf{a}\gets PS(\min(t_e,W))-PS(\min(t_s^-,W))$ \Comment{$O(\log n+m)$}
  \If{$t_e\le W$}
     \State \Return $(\mathbf{a},\textsc{final})$
  \EndIf
  \State $u\gets\max(W,t_s^-)$
  \State \Return $(\mathbf{a}+\mathit{sum}_L(u,t_e]+\mathit{sum}_T(u,t_e],\ \textsc{provisional})$
\EndFunction
\end{algorithmic}
\end{algorithm}

\stitle{Fault tolerance.} The index is checkpointed with the dataflow~\cite{DBLP:journals/pvldb/CarboneEFHRT17}: Tier~1 and the watermark are operator state and Tier~2 is written as immutable segments that a checkpoint refers to, so that each checkpoint writes only the segments added since the previous one. After a failure, Flink restores all state of the last checkpoint and rewinds the (replayable) sources; both tiers revert to their checkpointed contents, and the replay re-derives the outputs after the checkpoint, whose annotations do not depend on the order in which replay delivers tuples (Proposition~\ref{prop:order}). Hence, no contribution is indexed twice. Outputs that the sink had already emitted after the checkpoint are emitted again with the same deterministic identifiers, so that a consumer can discard them. Replay re-derives the same outputs, and thus the same index, under two conditions. First, watermarks must be data-driven; an idleness timeout, which advances watermarks on processing time, must be disabled. Second, no tuple may be late, i.e., $\delta$ must bound the disorder: under parallelism, whether a tuple behind the watermark of its own source instance is late downstream depends on how the watermarks of the other instances interleave, which replay need not reproduce.

%$\vspace{-2mm}
\section{Versioning How-Much Provenance} \label{section:versioning}

% \nikos{versioning is straightforward after temporal indexing We may shrink this section to make room for more important material.}

% The tasks defined so far consider a single output or a single window. In a long-running dataflow, however, the same query is evaluated again and again, and the contribution of a source is rarely stable; it grows or shrinks as input rates, data distributions, and the routing of tuples changes over time. Observing these changes is useful for monitoring a dataflow, for instance to detect when one source starts to dominate the contribution to a sink, or to notice load imbalance between the paths of a pipeline.
% As mentioned in \S\ref{sec:intro}, such comparisons cannot be made at the tuple level because it can be very expensive and the tuples behind the outputs of different windows are usually different. 

Versioning compares the how-much provenance of a channel to a sink between two time ranges, to reveal how its contribution changed.
\textit{Absolute} change compares a channel's contributions in the two ranges, and exposes per-channel anomalies: a
feed that breaks or lags delivers fewer tuples. \textit{Relative} change compares a channel's \textit{share} of all contributions, and exposes changes in composition: a
channel may keep its number of contributions while its share shrinks because another channel surged. 

\begin{definition}[Versioning how-much provenance, absolute]
\label{def:versioning-abs}
Given a channel $c_k$, a sink $K$, and two time ranges $[t_s,t_e]$ and $[t'_s,t'_e]$ with $t_s < t'_s$, the \emph{absolute versioning how-much provenance} of $c_k$ is the difference in the number of contributions of $c_k$ to the outputs of $K$ between the two ranges, $\Delta HMP(c_k \leadsto K,[t_s,t_e],[t'_s,t'_e]) = HMP(c_k \leadsto K,[t'_s,t'_e]) - HMP(c_k \leadsto K,[t_s,t_e])$.
\end{definition}

\begin{definition}[Versioning how-much provenance, relative]
\label{def:versioning-rel}
Let the \emph{contribution share} of $c_k$ in the outputs of $K$ in a time range $[t_s,t_e]$ be the fraction of their contributions that come from $c_k$,
\[\rho(c_k \leadsto K,[t_s,t_e]) = \frac{HMP(c_k \leadsto K,[t_s,t_e])}{\sum_{j=1}^{m} HMP(c_j \leadsto K,[t_s,t_e])}.\]
The \emph{relative versioning how-much provenance} of $c_k$ is the difference of share between two time ranges, $\Delta\rho(c_k \leadsto K,[t_s,t_e],[t'_s,t'_e]) = \rho(c_k \leadsto K,[t'_s,t'_e]) - \rho(c_k \leadsto K,[t_s,t_e])$.
\end{definition}

For example, in Figure \ref{fig:prefixsum}, between the ranges $[1,3]$ and $[4,6]$ the contributions of $S_1$ grow from 3 to 7, and its share from $3/13$ to $7/11$. If the channels overlap, the shares still sum to one but are shares of channel participations (\S\ref{sec:def:howmuch}). If no channel contributes to the outputs in the range, $\rho$ is undefined and returned as $\bot$ rather than as 0, which would assert a zero share. A versioning answer is final if the sink's watermark is past the queried ranges (\S\ref{sec:indexing}).

\vspace{-1mm}
\section{Experimental Evaluation} \label{sec:exps}
\looseness=-1
% We compare \name with GeneaLog~\cite{DBLP:journals/pc/Palyvos-Giannas19}, a fine-grained provenance framework that answers how-much questions by aggregating the individual source tuples that contribute to each result, and with Green, a baseline that propagates how-provenance polynomials \cite{DBLP:conf/pods/GreenKT07} (\S\ref{sec:exp-setup}). GeneaLog captures provenance eagerly while the dataflow runs, and it is implemented on Apache Flink, allowing a direct comparison on the same dataflows and hardware. We do not compare with Ariadne~\cite{DBLP:conf/debs/GlavicEFT13}, as it is built on Borealis~\cite{DBLP:conf/cidr/AbadiABCCHLMRRTXZ05}, which is no longer maintained. A lazy approach such as LPStream~\cite{DBLP:journals/pacmmod/YamadaKSAM25} would mostly measure the cost of replay. s2p~\cite{ye2021s2p} is tuple-level; its online mode does not record paths, and its offline mode replays like LPStream (\S\ref{sec:related}).

We compare \name with GeneaLog~\cite{DBLP:journals/pc/Palyvos-Giannas19}, an eager fine-grained provenance framework on Flink,
% which allows a direct comparison on the same dataflows and hardware, 
and with Green, a baseline that propagates how-provenance polynomials~\cite{DBLP:conf/pods/GreenKT07}.
% (\S\ref{sec:exp-setup}). 
We exclude Ariadne~\cite{DBLP:conf/debs/GlavicEFT13}, whose platform Borealis is no longer maintained, and LPStream~\cite{DBLP:journals/pacmmod/YamadaKSAM25}, where we would mostly measure replay (\S\ref{sec:related}). 
%We also exclude s2p~\cite{ye2021s2p}, as s2p's online mode counts distinct tuples, without paths, and s2p's offline mode replays the job (see \S\ref{sec:related}). %\rapper{@Sunny doublecheck this paragraph}

%\vspace{-2mm}
\subsection{Setup}\label{sec:exp-setup}
Experiments ran on a machine with an Intel Core i7-14700K 5.6GHz, 128GB of RAM and a 4TB NVMe SSD, under Ubuntu 24.04.3 LTS. All methods ran on Apache Flink 1.10.0 with OpenJDK 8, in standalone mode on this machine (one JobManager and one TaskManager with 48GB and the G1 collector), the versions on which GeneaLog was developed.

\begin{figure}[t]
    \centering
\includegraphics{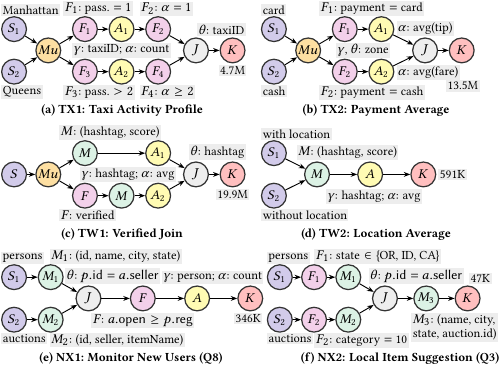} % drawn at column width (no scaling); TikZ source not available
\vspace{-7mm}
\caption{Dataflow summary. Virtual sources are shown as sources, and two sources that feed one operator are merged by a union. Window size/advance ($\mathit{WS}/\mathit{WA}$) of all windowed operators: 1h/10min (\textsf{TX1}, \textsf{TX2}), 30min/5min (\textsf{TW1}), 6h/1h (\textsf{TW2}), and 12h tumbling (\textsf{NX1}, \textsf{NX2}). All joins are windowed joins (\S\ref{sec:streams}).}
\label{fig:workflow}
\end{figure}

\looseness=-1
\stitle{Datasets and dataflows.} Figure~\ref{fig:workflow} summarizes the six dataflows that we tested,
%, two per dataset, 
with their operators and window size/advance.
%All datasets are published with our artifact.
From the NYC dataset~\cite{nyc_tlc_trip_data} (the first 10M taxi rides of January 2013), \textsf{TX1} is the running example of Figure~\ref{fig:intro}, whose four channels are (virtual source, branch) paths, with pickup-borough predicates as $S_1$, $S_2$, and \textsf{TX2} joins per-zone averages of card- and cash-paid rides (its two virtual sources). From 100K crypto-related tweets that we collected
and anonymized
%
% \footnote{The tweets are anonymized (no tweet ids, user data or text).}
from Twitter/X over 91d, \textsf{TW1} joins per-hashtag averages over all and over verified tweets, the two paths of one source, and \textsf{TW2} averages scores per hashtag, with tweets with and without a location as virtual sources. 
From the NEXMark benchmark~\cite{tufte2008nexmark} (500K persons, 2M auctions from a seeded NEXMark-style generator), \textsf{NX1} (Q8, plus a filter keeping auctions opened after the seller registered and a count of auctions per person) and \textsf{NX2} (Q3, whose unbounded join we window) join persons and auctions in a 12h tumbling window. The dataflows produce 47K to 19.9M outputs (next to each sink in Figure~\ref{fig:workflow}). The window-length sweep and the path-based queries use \textsf{TX1} and \textsf{TW1}. All methods read the input via the same source and watermark generator; they differ only in how they annotate tuples.

\looseness=-1
\stitle{Methods.} \textbf{No Prov} is the dataflow without provenance. \textbf{GeneaLog}~\cite{DBLP:journals/pc/Palyvos-Giannas19} attaches an id and three pointers to every tuple of every operator; at every network exchange (\texttt{keyBy}) its serializer replaces a tuple's graph by the set of its source tuples. Its sink retains the graph of every output, which GeneaLog needs to answer queries.  GeneaLog tuples use identity equality, as field equality undercounts in window aggregation. \textbf{Green}~\cite{DBLP:conf/pods/GreenKT07} propagates how-provenance polynomials of $\mathbb{N}[\hat{X}]$: every source tuple is a variable (for path channels, as in \textsf{TX1} and \textsf{TW1}, a (tuple, path prefix) pair), joins and aggregates multiply, and the answer is the exponent sum per channel of the output's monomial (\S\ref{sec:semirings}). Green answers HMP with one annotation entry per contributing source tuple. \textbf{\name} uses the two-tier index of \S\ref{sec:indexing}, which is built only for retained memory (\S\ref{sec:exp-capture}) and temporal HMP
(\S\ref{sec:exp-queries}, \S\ref{sec:exp-disorder}--\S\ref{sec:exp-old-prov}). \textbf{\name (no index)} differs from \name only in Tier~2: it uses the same Tier~1 
%the watermark has 
but appends the counters of every final output to a plain array, which a query binary-searches and scans. GeneaLog and Green keep their outputs behind the same Tier~1; their Tier~2 is a timestamp-ordered, append-only B-tree whose entries point to the graph or polynomial of an output. 
On all six dataflows, we verified that the per-output counts of Green (per channel) and GeneaLog (in total; a tuple reaching an output along two branches is in two source sets) equal those of \name. 

\looseness=-1
\stitle{Methodology.} Every timed configuration runs 3 times on a freshly started cluster, at parallelism 1 unless stated otherwise; we report the median, and in the figures the whiskers show the fastest and the slowest of the three runs. Runtime is Flink's job duration. Per-output queries are measured with the Java Microbenchmark Harness (JMH)~\cite{jmh}
% (3 forks, 10 warm-up and 5 measured iterations)
over the same 1,000 outputs for all methods, with 99.9\% confidence intervals. Temporal queries are timed after the stream ends on windows that the warm-up pass did not touch. Garbage-collection (GC) pauses stay in the measured runtime.

%\vspace{-3mm}
\subsection{Capture Overhead}\label{sec:exp-capture}
\begin{figure}[t]
  \centering
  \includegraphics[width=.9\columnwidth]{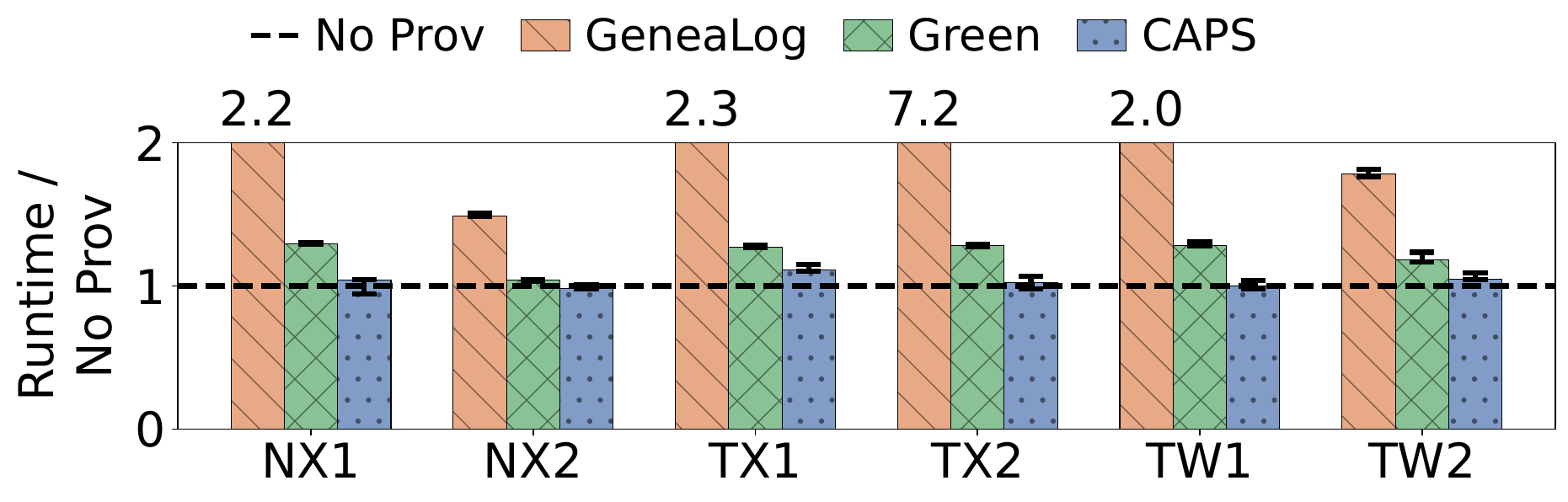}
  \vspace{-4mm}
  \caption{Runtime relative to the median of No Prov: median (bars) and fastest and slowest (whiskers) of three runs. Bars above 2 are cut off and labeled.}
  \label{fig:howmuch-overhead}
\end{figure}

\looseness=-1
\stitle{Runtime.} We first measure the overhead of capture, i.e., computing and propagating the provenance meta-data while the dataflow runs. Sinks build no index in these runs (see \S\ref{sec:exp-queries} for its cost). Figure~\ref{fig:howmuch-overhead} shows that \name adds less than 5\% to the runtime of No Prov, except on \textsf{TX1}, where it adds 11\%. Green adds 4\% on \textsf{NX2}, 18\% on \textsf{TW2} and 27\% to 29\% on the other four dataflows, as it multiplies polynomials at every join and aggregate. 
% \verify{The abstract says \name captures with less overhead than the polynomial baseline, but on NX2 Green adds 4\% and the text only says \name adds less than 5\%. Check the NX2 medians in \texttt{experiments/how\_much/how\_much\_runtime\_norm.csv}; if \name is not below Green there, write `less overhead than fine-grained provenance and, on five of six dataflows, the polynomial baseline' in the abstract.} \agent{Checked, the abstract holds. On \textsf{NX2} the medians are 1.065s for \name (0.98$\times$ of No Prov) and 1.127s for Green (1.04$\times$), and the ranges of the three runs do not overlap. \name is below Green and GeneaLog on all six dataflows.} 
GeneaLog adds 49\% to 616\%, the most on \textsf{TX2}, whose outputs have 159 contributing source tuples on average. GC pauses take 6.5s of 41s on \textsf{TX2} and 1.1s of 9s on \textsf{TW1}, against at most 0.17s for any other method; without them, GeneaLog is still six times slower than No Prov on \textsf{TX2}.

\begin{table}[t]
\centering
\caption{Retained meta-data (MB) for temporal HMP; 
% MB. Retained: kept to answer queries, 
computed from the outputs and annotation sizes / measured as the peak heap above No Prov (median of three runs). Peak live: annotation bytes held in window state at once, counted at run time, in timestamp order / in the actual run.}
\vspace{-3mm}
\label{tab:memory}
\scriptsize
\setlength{\tabcolsep}{2pt}
\resizebox{\columnwidth}{!}{%
\begin{tabular}{lrrr@{\hspace{6pt}}rrr}
\toprule
& \multicolumn{3}{c}{Retained (computed / measured)} & \multicolumn{3}{c}{Peak live (in order / actual run)} \\
\cmidrule(lr){2-4} \cmidrule(lr){5-7}
Dataflow & GeneaLog & Green & \name & GeneaLog & Green & \name \\
\midrule
\textsf{NX1} & 113 / 748 & 8.2 / 65 & \textbf{5.5} / \textbf{4.5} & 1.36 / 13.2 & 0.34 / 3.42 & \textbf{0.095} / \textbf{0.095} \\
\textsf{NX2} & 19.5 / 45 & \textbf{0.75} / \textbf{6.8} & \textbf{0.75} / 10.3 & 0.31 / 3.85 & 0.077 / 0.76 & \textbf{0} / \textbf{0} \\
\textsf{TX1} & 692 / 1,022 & \textbf{127} / 661 & 150 / \textbf{304} & 9.37 / 13.6 & \textbf{1.73} / \textbf{2.25} & 3.83 / 5.66 \\
\textsf{TX2} & 781 / 8,777 & 17,124 / 15,217 & \textbf{215} / \textbf{404} & 25.3 / 31.7 & 6.49 / 7.98 & \textbf{0.20} / \textbf{0.50} \\
\textsf{TW1} & 700 / 3,191 & 410 / 2,930 & \textbf{318} / \textbf{787} & 0.38 / 4.47 & \textbf{0.057} / \textbf{1.47} & 0.078 / 2.83 \\
\textsf{TW2} & 24.6 / 239 & \textbf{8.5} / 72 & 9.5 / \textbf{4.4} & 0.10 / 0.18 & \textbf{0.031} / \textbf{0.087} & 0.035 / 0.11 \\
\bottomrule
\end{tabular}}
% \vspace{-2mm}
\end{table}

\stitle{Retained memory.} 
Retained meta-data are what a method keeps at the sink to answer temporal HMP over the entire history. We compute them with 8B per counter, variable, or pointer: $8nm$ bytes for \name, the variables of every output's monomial for Green, and 32B per tuple emitted by any operator for GeneaLog. We also measure them as the peak heap above that of No Prov, with the sources paced to 60s and a GC forced every second; this includes the object overhead of the JVM, and values below 10MB are within noise. Table~\ref{tab:memory} (left) shows that \name retains 2.2 to 26 times less computed meta-data than GeneaLog. Green computes less meta-data than \name where outputs have fewer contributors than \name has channels (\textsf{TX1}, \textsf{TW2}), but measures more on every dataflow except \textsf{NX2}, where both are near the noise level, and grows with the contributors (\textsf{TX2}: 15GB against 0.4GB). On \textsf{TX2}, the measurement of Green is a lower bound, as a forced GC of its 15GB heap takes up to 20s. GeneaLog measures 1.5 to 11 times its computed size, as its graphs also hold the source sets built at every exchange.

\looseness=-1
\stitle{Live memory.} At run time, we add the annotation bytes of every (key, window pane) of every operator and subtract them when the pane is purged. Table~\ref{tab:memory} (right) reports the peak of the sum as if events were processed in timestamp order, and as it occurred in the actual run, where the sources race ahead of the windows. The live state of \name depends on neither the stream length (\S\ref{sec:instr:analysis}) nor, in our dataflows, the number of contributors, and stays up to $4{,}000\times$ (in order) and $430\times$ (actual run) below its retained index.
On \textsf{NX2} it is zero: the only stateful operator joins the two sources, whose tuples carry no annotation until the join emits a pair. \name holds less than GeneaLog everywhere, and Green holds less than \name where outputs have few contributors (\textsf{TX1}, both Twitter dataflows). Both hold in timestamp order and in the actual run, where the peaks are higher because more panes are open at once. 
%\todo{explain why the actual run inflates \name more than GeneaLog and Green (e.g., \textsf{TW2}: 1.70 vs 0.10MB), or the reviewers will ask} 
The actual-run peak of \name varies by at most 4\% across runs. With many contributors, the state of Green and GeneaLog grows with them (\textsf{TX2}: 6.5MB and 25MB against 0.2MB).

\subsection{Per-output Query Cost}\label{sec:exp-traversal}
\begin{figure*}[t]
  \centering
  \begin{tabular}{@{}ccc@{}}
  \raisebox{0mm}{\includegraphics[width=0.32\textwidth]{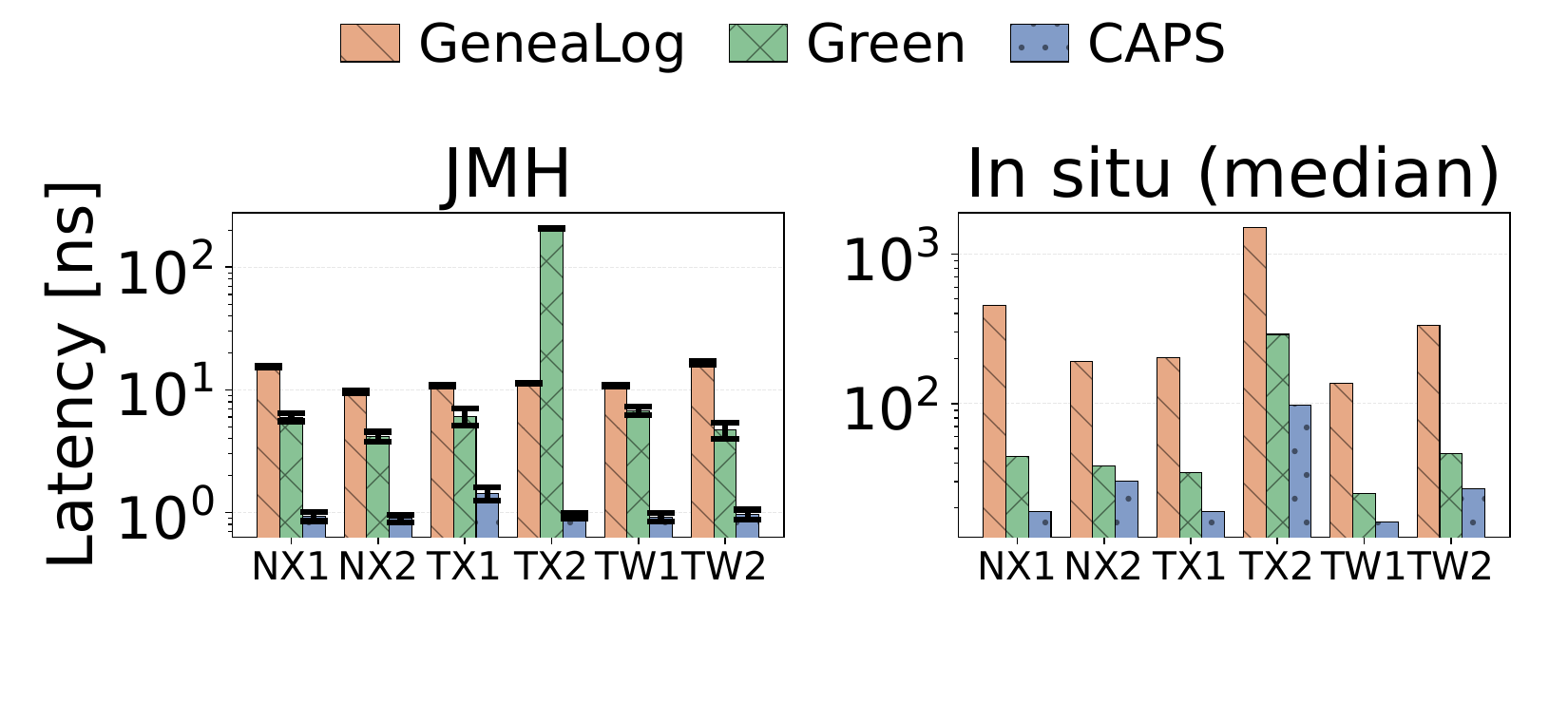}} &
  \raisebox{0mm}{\includegraphics[width=0.32\textwidth]{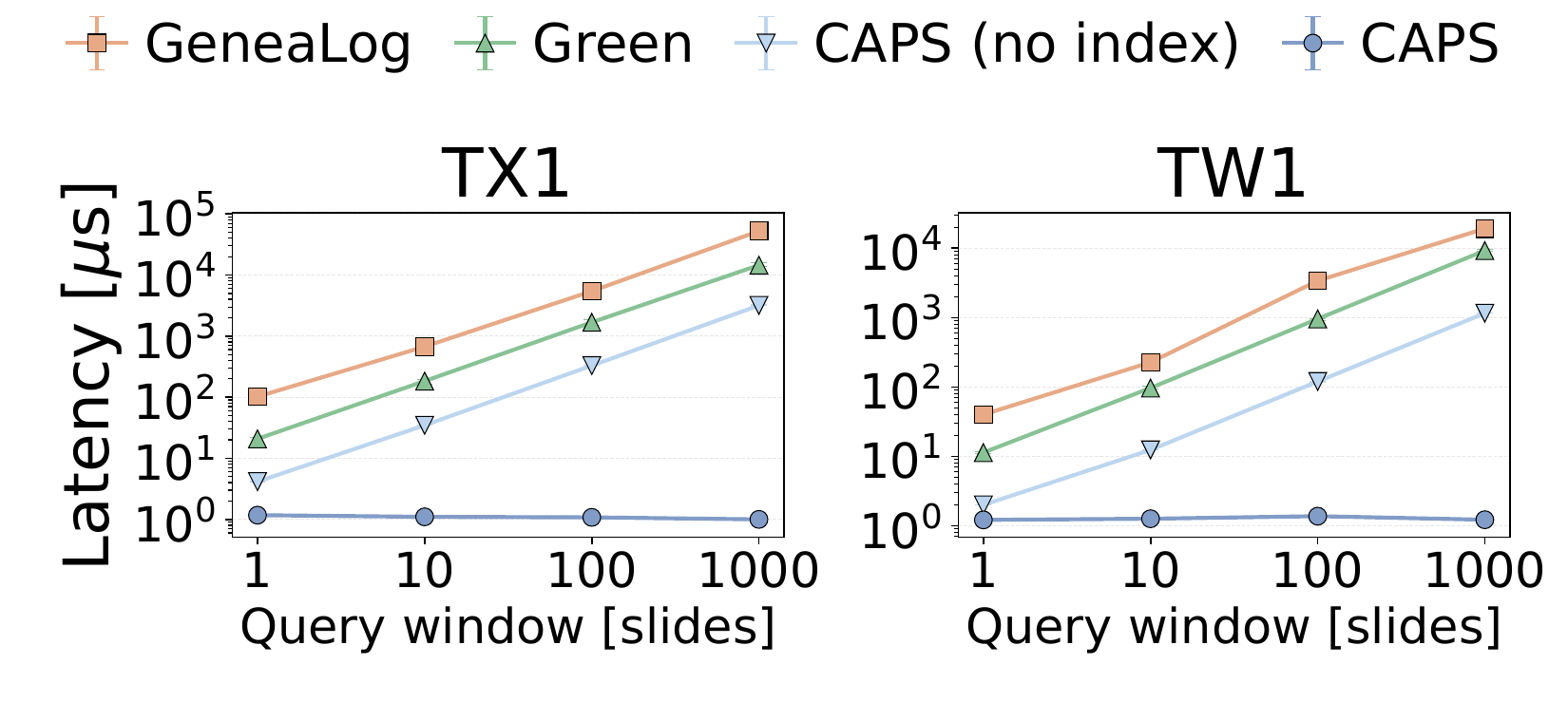}} &
  \raisebox{0mm}{\includegraphics[width=0.32\textwidth]{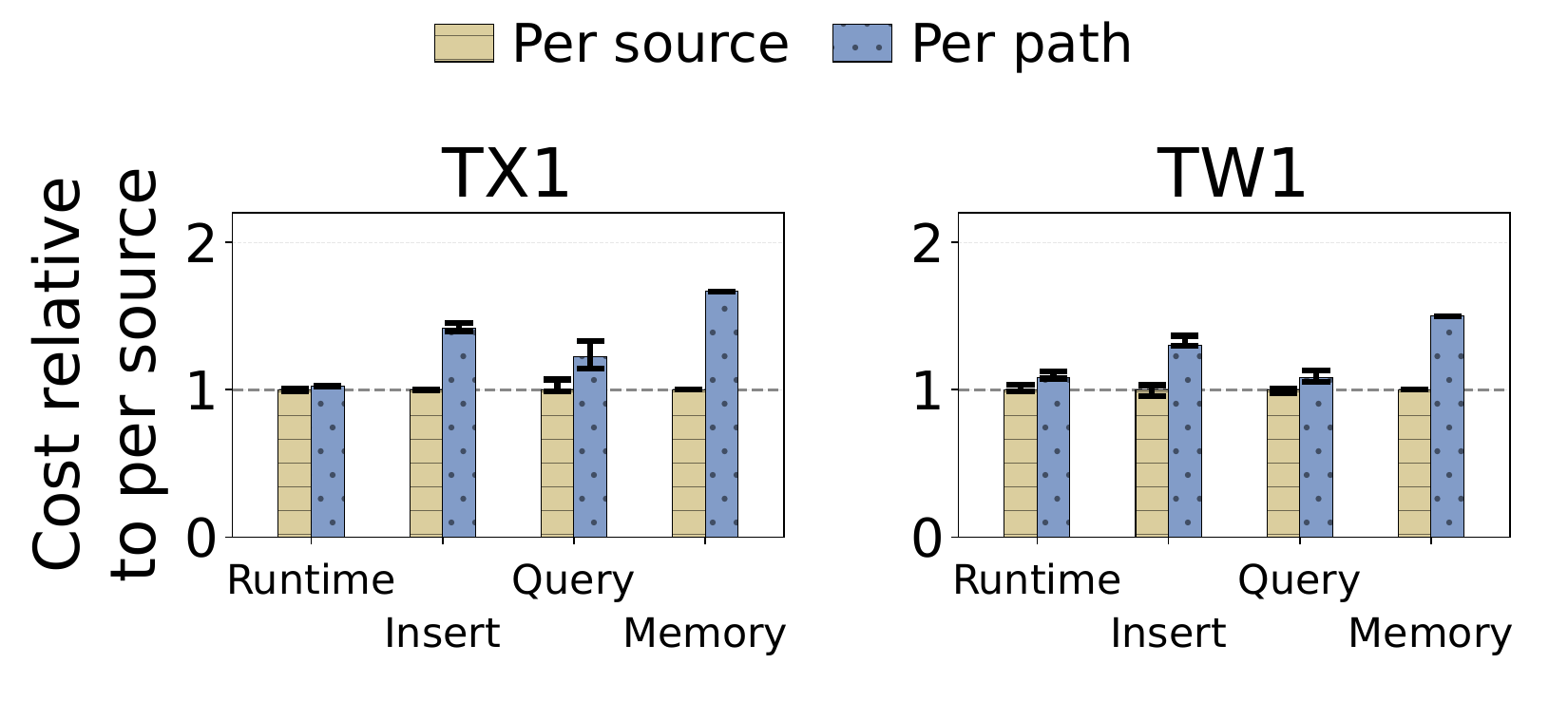}}\\[-3mm]
  (a) Per-output query latency & (b) Latency vs.\ query window length & (c) Per source vs.\ per path
  \end{tabular}
  \vspace{-4mm}
  \caption{(a) Per-output query latency: JMH over the same 1,000 outputs (whiskers: 99.9\% confidence interval) and median of the queries timed in the stream. (b) Latency of temporal how-much queries vs.\ query window length (log--log). (c) Cost of path channels relative to origin-only channels (``per source'').}
  \label{fig:querycosts}
\end{figure*}

\looseness=-1
A per-output query asks how many contributions each channel made to an output. \name reads the counters the output carries, Green applies $h_\pi$ to the output's monomial (\S\ref{sec:semirings}), and GeneaLog walks the output's graph backwards. Figure~\ref{fig:querycosts}(a, left) shows that \name answers in about 1ns, Green in 4ns to 7ns except on \textsf{TX2} (208ns for 188 variables per output in our sample, against 159 over all outputs), and GeneaLog in 9.7ns to 17ns. GeneaLog's cost does not grow with the contributing set, which ranges from 1.9 (\textsf{TW2}) to 188 (\textsf{TX2}) source tuples per output in this sample. Its walk stops at the last exchange and reads the sizes of the sets its serializer built there, a cost GeneaLog pays at capture time instead (\S\ref{sec:exp-capture}). It returns only the total over all channels, so its times on \textsf{TX1}, \textsf{NX1} and \textsf{TW2} are lower bounds.
% It returns the total over all channels: the set sizes are per-channel counts only where each input of that exchange carries one channel (\textsf{TX2}, \textsf{TW1}, \textsf{NX2}); on \textsf{TX1}, \textsf{NX1} and \textsf{TW2}, grouping the source tuples by channel adds work that grows with them, so these times are lower bounds for a per-channel answer. 
Queries timed in the stream (Figure~\ref{fig:querycosts}(a), right) also include the cost of a cold query and keep the order, except on \textsf{TX2}, where GeneaLog becomes slower than Green.

\vspace{-2mm}
\subsection{Temporal How-Much Queries}\label{sec:exp-queries}
\begin{figure}[t]
  \centering
  \includegraphics[width=0.9\columnwidth]{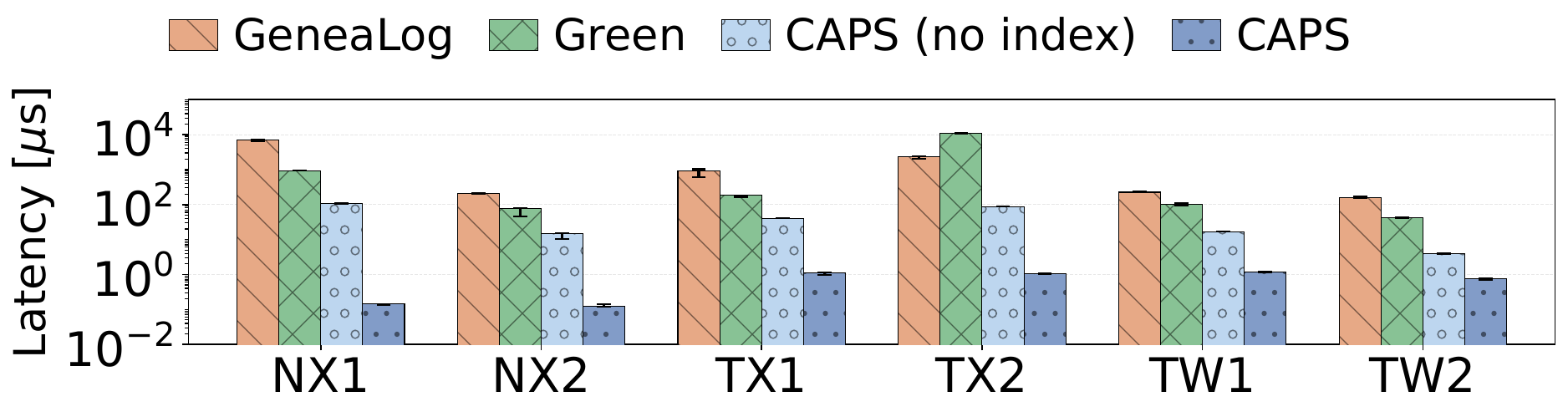}
  \vspace{-3mm}
  \caption{Average latency of temporal how-much queries (median of three runs, whiskers min--max).}
  \label{fig:query-latency}
\end{figure}

\looseness=-1
While the dataflow runs, the sink indexes every output; when the stream ends, we execute 1,000 temporal HMP queries. Due to space limits, we do not report versioning queries, however, their times can be easily derived, as a versioning query costs two temporal queries for every method. 
% and we do not evaluate it separately.}
Each temporal query covers ten slides ($10\cdot\mathit{WA}$) of the dataflow's window and starts at a uniformly random time. As Figure~\ref{fig:query-latency} shows, \name is by far the fastest method,
% answering every how-much query in 0.1\textmu s to 1.2\textmu s, 
since it only descends the index twice and subtracts two prefix sums, no matter how many outputs fall in the window. 
%Without the index, 
\name (no index) has to scan and aggregate these outputs and becomes 5 to 740 times slower, but still beats Green and GeneaLog, which also visit every output in the window, and at each visit GeneaLog reads the size of a source set, while Green folds a polynomial. On \textsf{TX2}, where outputs have the most contributors, this makes Green the slowest method. The prefix sums thus contribute a factor of 5 to 740; Green or GeneaLog could use them too, after reducing each output to its counts at the sink (\S\ref{sec:exp-traversal}), but would keep their capture overhead (\S\ref{sec:exp-capture}). 
% \verify{The new claims were read off Figure~10 (pixel estimates): \name (no index) is faster than Green (4.4 to 120$\times$) and GeneaLog (14 to 62$\times$) on all six dataflows, and GeneaLog is about 46,000$\times$ slower than \name on NX1, which supports ``more than four orders of magnitude'' in \S1. Check these against the raw latencies, per dataflow: \name (no index) / \name, Green / \name (no index), and GeneaLog / \name (no index). If they differ, update `5 to 740', `still beats' and the introduction. The raw latencies are in \texttt{experiments/queries/queries\_howmuch\_bar.csv} of the full artifact run.} \agent{Checked against the raw latencies, all claims hold. \name (no index) / \name: 5.1 to 739$\times$. Green / \name (no index): 4.5 to 125$\times$. GeneaLog / \name (no index): 13 to 66$\times$. GeneaLog / \name on \textsf{NX1}: about 49,000$\times$. No change is needed in the text.}
% Overall, \name is the fastest by orders of magnitude.}

\stitle{Effect of the query window length.} From 1 to 1,000 slides on \textsf{TX1} and \textsf{TW1} (Figure~\ref{fig:querycosts}(b)), \name stays around 1.2\textmu s, while the competitors grow linearly; this is expected, as \name's cost is independent of the temporal HMP range, while competitors scan outputs.

\stitle{Index maintenance.} Inserting an output into both tiers costs 40ns to 110ns, for \name, \name (no index), and Green. As the outputs of a sink subtask arrive in timestamp order, the index almost always just appends them, and maintaining it online keeps the runtime within 1.0 to 1.2 times that of No Prov at parallelism 1 to 8 (\S\ref{sec:exp-disorder}). 
Keeping the waiting outputs in a red-black tree instead made \name 70\% slower than No Prov on \textsf{TW1}.

\stitle{Path-based queries.} We compare path channels with origin-only channels on four costs of \name: retained memory, insertion into the index, temporal query latency and runtime. The four channels of \textsf{TX1} and the two of \textsf{TW1} are paths, so their latencies above are already path-based. Compared to origin-only counters (two and one), Figure~\ref{fig:querycosts}(c) shows that path counters cost sub-linearly: memory grows by 1.7$\times$ and 1.5$\times$. This is  below the $2\times$ counter ratio, since every record also stores a timestamp; insertions and queries grow even less, and the dataflow takes 2\% and 8\% longer. Path granularity is thus affordable.

\begin{figure}[t]
  \centering
  \includegraphics[width=0.7\columnwidth]{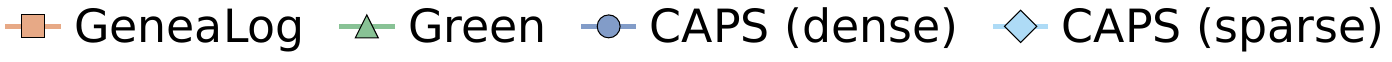}\\
\includegraphics[width=0.24\columnwidth]{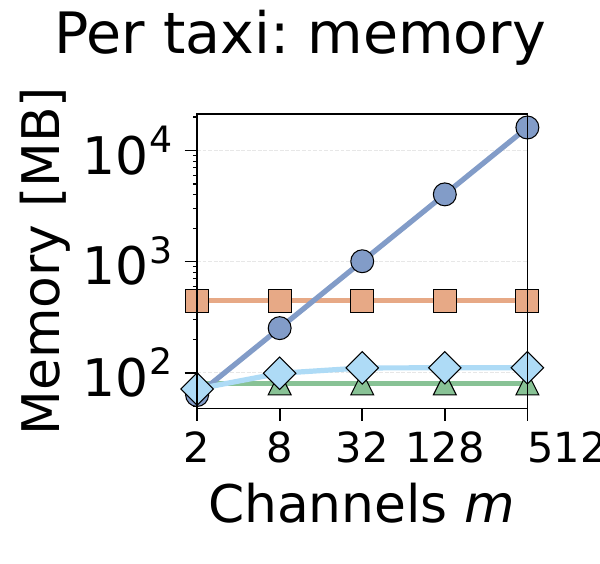}
\includegraphics[width=0.24\columnwidth]{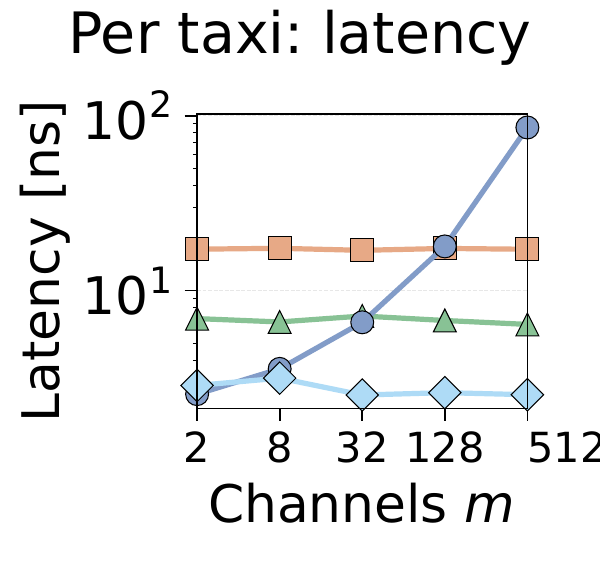}
\includegraphics[width=0.24\columnwidth]{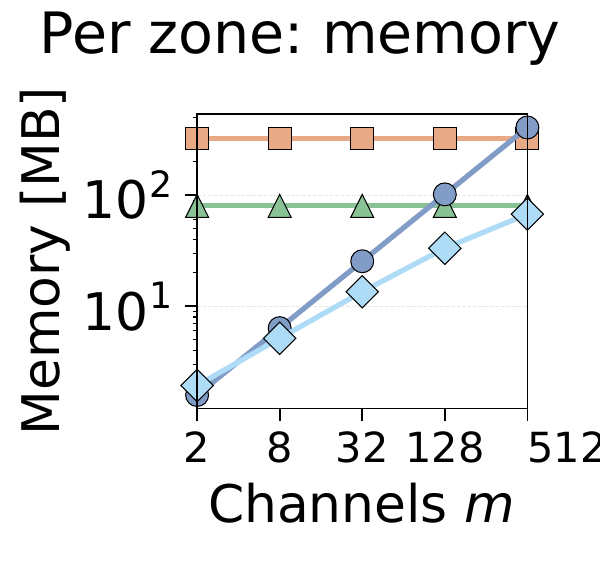}
\includegraphics[width=0.24\columnwidth]{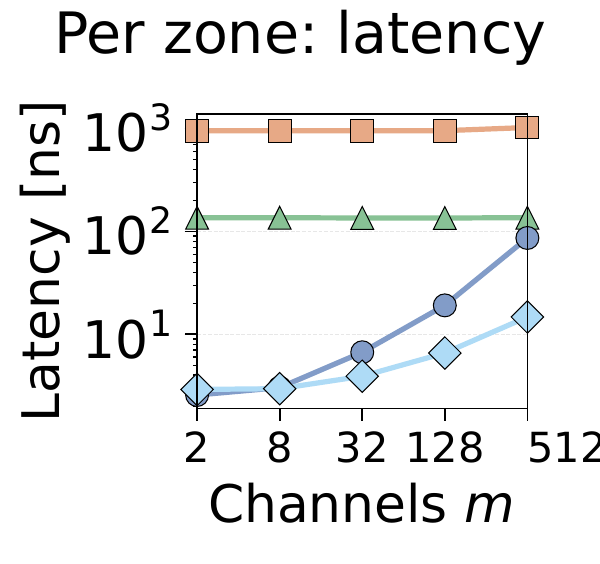}
  \vspace{-4mm}
  \caption{Retained meta-data (computed as in Table~\ref{tab:memory}) and per-output query latency (JMH) on the taxi data against the number of channels $m$, for outputs per taxi (left two) and per zone (right two).}
  \label{fig:channels}
\end{figure}

\vspace{-2mm}
\subsection{Scalability in the Number of Channels}\label{sec:exp-channels} 
\looseness=-1
Typical dataflows, like the ones we have used so far, have a small number $m$ of channels. Since the cost of \name depends on $m$, a natural question is whether \name scales in extreme cases where $m$ is large.
We vary $m$ over 2, 8, 32, 128 and 512 on the NYC taxi data, with a synthetic dataflow in which every ride is a source tuple that a virtual-source predicate assigns to one of $m$ channels; the rides are then grouped by a key, and a 1h tumbling window (windows do not overlap) per key counts the rides of the key in that hour. Input, windows and outputs are identical for every $m$; only the number of counters of an annotation changes. In \emph{per taxi}, the key is the taxi id and the predicate is the pickup zone modulo $m$: an output (a taxi and an hour) has 2.5 contributing rides on average, which touch 2.3 channels on average at $m{=}512$. In \emph{per zone}, the key is the pickup zone and the predicate is the taxi id modulo $m$: an output (a zone and an hour) has 101 contributing rides, which touch 57 channels on average at $m{=}512$. Besides the dense counters of \name (\emph{\name (dense)}), we evaluate \emph{\name (sparse)}, which stores only the non-zero counters of an output as (channel, count) pairs (\S\ref{sec:instr:analysis}).
Figure~\ref{fig:channels} shows that the retained meta-data and the query time of dense \name grow linearly in $m$. 
%At $m{=}512$ it retains 16GB per taxi and 0.4GB per zone, and a query takes 86ns. 
% : about 250ns at $m{=}512$ per taxi, for dense and sparse \name and for Green. 
In {\em per taxi}, 
the runtime of dense \name grows from 1.1 to 3.9 times that of No Prov as $m$ goes from 2 to 512, while sparse stays at 1.2$\times$ to 1.3$\times$; 
dense \name matches the query time of Green at $m{=}32$ and of GeneaLog at $m{=}128$, becomes slower beyond that, and retains more than GeneaLog from $m{=}32$ on. On the other hand, the memory and query time of sparse \name grow only with the channels an output actually touches. 
In {\em per taxi},
sparse \name
%, its memory grows from 71MB at $m{=}2$ to about 110MB by $m{=}32$ and then stays flat, while query time remains constant. It 
retains more than Green from $m{=}8$ on,
% (which stores only the 2.5 contributing rides of an output) at $m{=}2$ and more from $m{=}8$ on, 
but it is the fastest to query. In {\em per zone}, where outputs have many contributors, sparse \name retains less data than Green at every $m$. Up to $m{=}128$ it answers 20 to 50 times faster than Green and more than two orders of magnitude faster than GeneaLog.
% , which walks all 101 rides of an output here (no exchange follows the window).
% Unlike in \S\ref{sec:exp-traversal}, no exchange follows the window here, so GeneaLog walks the 101 contributing rides of an output instead of reading one source set. At $m{=}512$, where an output touches 57 channels, it takes 15ns, still much faster than Green and GeneaLog. 
%In {\em per taxi}, 
% \cfix{Per taxi, the runtime of dense \name grows from 1.1 to 3.9 times that of No Prov ($m{=}2$ to 512), while sparse \name stays at 1.2 to 1.3 times.}
% (replaced; redundant with the Figure sentence above) The retained memory and runtime of dense \name grow linearly with $m$, as it keeps (and reads) one counter per channel for every output in both variants, i.e., $8nm$ bytes.
%from 1.1 times that of No Prov at $m{=}2$ to 1.9 times at $m{=}128$ and 3.9 times at $m{=}512$, while sparse \name stays at 1.2 to 1.3 times for every $m$ and runs faster than Green and GeneaLog. The prefix-sum index keeps one counter per channel for every output in both variants, so it takes $8nm$ bytes.

\stitle{Path channels.}
% , when the (virtual) sources are 
% The queries evaluated in previous work on streaming provenance \cite{DBLP:journals/pc/Palyvos-Giannas19, DBLP:journals/pvldb/Palyvos-Giannas20, DBLP:journals/pvldb/Palyvos-Giannas22, DBLP:journals/pacmmod/YamadaKSAM25} have one to three paths from a source to a sink. To test many more, 
We compare a synthetic dataflow (2M records, 34K outputs) with $m$ from 2 to 512, in which the $m$ channels are $m$ separate branches (a filter on the source id modulo $m$ in each) that merge before the window, against the same dataflow with $m$ channels on one path.
%We also ran a synthetic dataflow (2M records, 34K outputs) in which the $m$ channels are $m$ separate branches (a filter on the source id modulo $m$ in each) that merge before the window, against the same dataflow with $m$ channels on one path. 
In both variants, dense \name retains 139MB and answers a query in 88ns at $m{=}512$, and stays within about 10\% of No Prov for every $m$. When the source instead feeds three nested levels of 8-way multiplexes (512 paths) that two aggregates and a join recombine, \name also stays within about 10\% of No Prov and answers in 84ns at $m{=}512$: the cost of \name depends on the number of declared channels, not on how paths nest or recombine.

%\name stays within about 10\% of No Prov for every $m$.}

\begin{table}[t]
\centering
\caption{\looseness=-1 Disorder, parallelism 4. Left: wrong answers (\%) when records are delayed by up to $D$ but the watermark does not wait ($\delta{=}0$); median of three runs. Right: outputs waiting to become final ($D{=}\delta{=}60$s), with one index per sink instance / a single global one: the most waiting outputs at once and their bound, the Tier-1 cost per output, the time until 99\% of outputs are final, and the runtime of \name relative to No Prov.}
\vspace{-3mm}
\label{tab:disorder}
\scriptsize
\setlength{\tabcolsep}{2pt}
\resizebox{\columnwidth}{!}{%
\begin{tabular}{lrrrr@{\hspace{6pt}}rrrrr}
\toprule
& \multicolumn{4}{c}{Wrong answers (\%), $\delta{=}0$} & \multicolumn{5}{c}{Per sink / global index, $D{=}\delta{=}60$s} \\
\cmidrule(lr){2-5} \cmidrule(lr){6-10}
& & & & & \multicolumn{2}{c}{Waiting outputs} & Cost per & Final after & \name / \\
\cmidrule(lr){6-7}
Dataflow & $D{=}10$s & 60s & 5min & 30min & Peak & Bound & output [ns] & [ms] & No Prov \\
\midrule
\textsf{NX1} & 0 & 0 & 21 & 100 & 8.8K / 35.6K & 36.3K / 105K & 46.8 / 184 & 23.6 / 102 & 0.97 / 1.11 \\
\textsf{NX2} & 0 & 0 & 0 & 93 & 2.17K / 9.04K & 4.70K / 24.5K & 72.2 / 307 & 31.7 / 53.8 & 1.02 / 1.06 \\
\textsf{TX1} & 24 & 71 & 99 & 100 & 28.9K / 112K & 106K / 413K & 29.1 / 244 & 61.8 / 156 & 1.08 / 1.14 \\
\textsf{TX2} & 89 & 99.8 & 100 & 100 & 150K / 577K & 622K / 2.23M & 33.2 / 185 & 37.7 / 395 & 1.11 / 1.82 \\
\textsf{TW1} & 0.1 & 0.1 & 11 & 92 & 558K / 3.07M & 1.48M / 6.31M & 24.7 / 178 & 115 / 1,026 & 1.17 / 1.84 \\
\textsf{TW2} & 0.2 & 1.9 & 28 & 95 & 41.5K / 332K & 84.1K / 409K & 47.6 / 242 & 35.2 / 150 & 1.07 / 1.09 \\
\bottomrule
\end{tabular}}
\vspace{-2mm}
\end{table}

\vspace{-2mm}
\subsection{Disorder, Skew, Parallelism and Late Data}\label{sec:exp-disorder}
We run \name with its two-tier index on all dataflows at parallelism 4: four source instances read the input in parallel, and every sink instance keeps its own index. To create disorder, each source delays every record by a random amount of up to $D$. The watermark waits for records that are up to $\delta$ behind; a record that arrives even later is late, i.e., it misses a window or is dropped by a join. 
%and is not counted in any answer. 
Inside the dataflow, disorder can only make records late, since annotations are added (Proposition~\ref{prop:order}); at the sink, we measure how many outputs wait in Tier~1 and for how long.

\stitle{Correctness.} At full speed, one watermark step spans hours of event time and absorbs any disorder of minutes. We therefore slow the sources down (22d to 91d of event time in 240s to 300s) and emit a watermark every 1ms, so that the watermark advances in steps of 14s to 8min, comparable to $D$. In each run, we execute the 1,000 how-much queries of \S\ref{sec:exp-queries} and compare their answers with those of a run without delays. 
With $\delta \geq D$ ($D$ from 0 to 30min), no record is late and no answer differs, on any of the six dataflows. Table~\ref{tab:disorder} (left) shows that the same runs with $\delta < D$ lose records and answers: on \textsf{TX2}, $D{=}10$s with $\delta{=}0$ already makes 89\% of the answers wrong, and $D{=}30$min makes two thirds of the input late. $\delta{=}D/2$ reduces the loss without removing it, and selective or sparse dataflows lose less (\textsf{NX1}, \textsf{NX2}, \textsf{TW1}, \textsf{TW2}).

\looseness=-1
\stitle{Waiting outputs and finality.} The remaining runs are at full speed ($D{=}\delta{=}60$s, a watermark every 50ms; Table~\ref{tab:disorder}, right). An index per sink instance receives the watermark of the operator just before it, so it holds only the outputs of one watermark step, independently of $D$. A single global index must also wait for the slowest of the four upstream instances and holds about four to eight times more. In every configuration we ran (varying $D$, $\delta$, parallelism, skew and the index layout), the waiting outputs stay below the bound $(g+\sigma)\times$ peak output rate of \S\ref{sec:indexing} with the \emph{measured} gap $g$; with the configured 50ms, the bound fails in about 40\% of the configurations, as Flink's timer fires about 1s late, so the bound is not an a-priori guarantee. An output becomes final 1.4ms to 13ms (median) after it reaches the sink, within $g+\sigma$. An idleness timeout, which lets the watermark advance while a source is silent, must be used with care: a 20ms timeout lets the watermark overtake a slow source and makes 24\% to 28\% of the input late (\textsf{NX1}, \textsf{TX2}, \textsf{TW1}), whereas without it nothing is lost.
% TODO (review P9): provisional queries (t_e > W, cost O(log n + m log B)) are never timed; all
% temporal queries run after the stream ends. Issue queries mid-stream in these runs and report
% their latency next to that of final ones.

%\looseness=-1
\stitle{Overhead, parallelism and skew.} With per-subtask shards, \name with its online index takes 1.0 to 1.2 times the runtime of No Prov for $D$ from 0 to 5min, parallelism from 1 to 8 and a four times slower reader, and both scale alike with parallelism. 
% (\textsf{TX2}: No Prov from 6.4s to 2.9s, \name from 6.5s to 3.1s). 
With this disordered input, No Prov is slower than in Figure~\ref{fig:howmuch-overhead} (\textsf{TX2} at parallelism 1: 6.4s against 5.7s).
Disorder adds nothing measurable to the overhead of \name over No Prov, since windowed operators emit in timestamp order. The overhead grows with the number of outputs: Zipf-skewed keys (exponent 1) multiply the outputs of \textsf{TX2} by six and raise its ratio to 1.35, while \textsf{TW1}, whose output count barely changes, stays at 1.15. One global sink costs 1.8$\times$ compared to No Prov on \textsf{TX2} and \textsf{TW1}, as all index work runs on one thread over out-of-order input; per-subtask shards, merged at query time, are the scalable deployment.

\vspace{-2mm}
\subsection{Recovery}\label{sec:exp-recovery}
\looseness=-1
On all dataflows, we fail the job in two ways: an exception in the source after 60\% of its input, and a \texttt{kill -9} of the TaskManager after three checkpoints, at parallelism 1 without disorder and at parallelism 4 with $D{=}\delta{=}60$s. The sources are paced to 60s, so that the failure falls mid-run, and with disorder a watermark is emitted every 1ms, as in the paced runs of \S\ref{sec:exp-disorder}.  After the restart, the answers to 1,000 how-much queries, the contents of Tier~2 and the per-channel totals are identical to those of a failure-free run with checkpointing in the same setting, in all 24 runs with a failure, and no run saw a late record or an output behind the sink's watermark, as deterministic replay requires (\S\ref{sec:indexing}). The sink emits up to 10\% of its outputs a second time; removing duplicates by their deterministic ids leaves exactly the outputs of the run without failure. A restart takes 2s to 3s, of which restoring the index takes less than one, and Flink needs about 5s more to detect a killed TaskManager. Checkpointing adds at most 13\% to the runtime at parallelism 1 and 21\% at parallelism 4.

\vspace{-2mm}
\subsection{Handling Old Provenance}\label{sec:exp-old-prov}

\subsubsection{Expiring Old Provenance.} \label{sec:exp-expiry}
The sink feeds every output into two live indexes: one that never expires and one that, every 6h of event time, expires all records older than a 7d horizon; we sample the memory of both. When the stream ends, we execute 1,000 how-much queries whose windows lie entirely inside the retained horizon, with the same window length and random starts.

Table~\ref{tab:oldprov} (left) shows the expiring index retains between 4.9\% of the records on \textsf{TW1}, whose stream spans about three months, and 32.9\% on \textsf{TX1}, whose stream spans about three weeks. Its memory is bounded by the horizon, whereas the never-expiring index grows linearly with the stream: on \textsf{TW1} the former holds 23.5MB against 477.8MB, a 20$\times$ reduction. An expiry call takes 2\textmu s to 11\textmu s on average, and the query latency is essentially unchanged; it is lower than in Figure~\ref{fig:query-latency} because only the Tier-2 lookup is timed and the last 7d of the index stay in the CPU cache. Expiry thus bounds memory at negligible cost, but queries behind the horizon can no longer be answered.

\begin{table}[t]
\centering
\caption{Old provenance with a 7d horizon. Expiry (\S\ref{sec:exp-expiry}): records of the never-expiring index, fraction kept, index memory (incl.\ timestamps) and in-horizon query latency of Tier~2 never expiring / with expiry, and expiry-call cost. Summarization (\S\ref{sec:exp-summarize}): average relative error of fixed 1d queries in the summarized region, per bucket width.}
\vspace{-3mm}
\label{tab:oldprov}
\scriptsize
\setlength{\tabcolsep}{2pt}
\resizebox{\columnwidth}{!}{%
\begin{tabular}{lrrrrrrr@{\hspace{6pt}}rrrr}
\toprule
& \multicolumn{7}{c}{Expiry} & \multicolumn{4}{c}{Summarization} \\
\cmidrule(lr){2-8} \cmidrule(lr){9-12}
& & & \multicolumn{2}{c}{Memory [MB]} & Expiry & \multicolumn{2}{c}{Query [\textmu s]} & \multicolumn{4}{c}{error (\%)} \\
\cmidrule(lr){4-5} \cmidrule(lr){7-8} \cmidrule(lr){9-12}
Dataflow & Records & Kept & never & 7d & [\textmu s] & never & 7d & 1h & 6h & 1d & 7d bkt \\
\midrule
\textsf{NX1} & 346K & 25.0\% & 8.30 & 2.08 & 6.6 & 0.13 & 0.12 & 0.0 & 0.3 & 0.6 & 0.9 \\
\textsf{NX2} & 47K & 24.8\% & 1.13 & 0.28 & 3.9 & 0.10 & 0.09 & 0.1 & 0.6 & 1.4 & 2.3 \\
\textsf{TX1} & 4.7M & 32.9\% & 187.8 & 61.8 & 10.1 & 0.40 & 0.47 & 0.4 & 2.7 & 9.8 & 50.1 \\
\textsf{TX2} & 13.5M & 32.1\% & 323.2 & 103.9 & 11.2 & 0.43 & 0.41 & 0.1 & 0.7 & 5.6 & 11.7 \\
\textsf{TW1} & 19.9M & 4.9\% & 477.8 & 23.5 & 4.9 & 0.37 & 0.44 & 0.2 & 1.0 & 2.9 & 18.6 \\
\textsf{TW2} & 591K & 5.1\% & 14.2 & 0.72 & 2.0 & 0.17 & 0.17 & 0.5 & 0.8 & 2.8 & 19.4 \\
\bottomrule
\end{tabular}}
\vspace{-2mm}
\end{table}

\vspace{-2mm}
\subsubsection{Summarizing Old Provenance.} \label{sec:exp-summarize}
We use bucket widths of 1h, 6h, 1d, and 7d. The index keeps the last 7d exact and, every 6h, folds older records into the summary B-tree of \S\ref{sec:indexing}; a call costs 4.7\textmu s to 8.6ms, depending on how many records it folds. When the stream ends, we execute the same 1,000 how-much queries for every bucket width, each with a 1d range and a uniformly random start in the summarized region, the worst case for accuracy, and report the average relative error $|\mathit{est}-\mathit{exact}|/\mathit{exact}$ against an exact index rebuilt from the raw records.

Table~\ref{tab:oldprov} (right) shows the errors. The summaries take 0.1KB to 65KB: on \textsf{TW1} with 1h buckets, the index holds 23.6MB of exact records and 65KB of summaries, against 477.8MB uncompressed. 
Queries take at most 0.2\textmu s.
Buckets narrower than the 1d query give errors below 0.6\% with 1h and below 3\% with 6h buckets on all six dataflows, since whole buckets are summed exactly. Wider buckets rely on the proportional estimate: with 7d buckets, the error reaches 19.4\% on \textsf{TW2} and 50.1\% on \textsf{TX1}, whose stream has 10min bursts and day-night cycles, but stays below 1\% on \textsf{NX1}, where wide buckets smooth out its 12h bursts. Summarization is thus accurate if buckets are narrower than the finest granularity at which old data is queried.

%\vspace{-2mm}
\section{Related Work}\label{sec:related}

%We organize it into fine-grained and coarse-grained approaches,provenance models, training-data attribution and quantitative approaches, and position how-much provenance among provenance models and training-data attribution. 

\stitle{Fine-grained provenance}
maps each output value to the exact input tuples that generated it \cite{DBLP:conf/icde/CuiW00,DBLP:journals/ftdb/CheneyCT09,DBLP:conf/debs/GlavicEFT13,DBLP:conf/icde/MullerE22,DBLP:conf/btw/GlavicEFT11, DBLP:journals/pvldb/ZhengI20,DBLP:conf/edbt/MissierPB10,DBLP:conf/sigmod/Yao22,DBLP:conf/dmsn/HuqWA10, DBLP:journals/pc/Palyvos-Giannas19, DBLP:journals/pvldb/Palyvos-Giannas22, DBLP:journals/pvldb/Palyvos-Giannas20, DBLP:journals/pvldb/InterlandiSTGYK15}. %For example, rather than identifying an entire table as the source, a fine-grained solution isolates the exact rows aggregated to compute a result, such as a customer's monthly spending average. Tracking fine-grained provenance is a well-studied problem that has attracted significant attention in the database community.
In data stream processing, Ariadne \cite{DBLP:conf/debs/GlavicEFT13, DBLP:journals/toit/GlavicEFT14},  an extension of Borealis \cite{DBLP:conf/cidr/AbadiABCCHLMRRTXZ05},  enables tuple-level  provenance by instrumenting stream operators, supports both eager and lazy evaluation, and propagates annotations with low runtime overhead. %\rwcheck{this sentence starts ``In data stream processing'', but the second Ariadne~\cite{DBLP:conf/sigmod/PapavasileiouYD19} is a graph-analytics system, not a stream processor; move it to the general list or say why it is relevant.}
GeneaLog \cite{DBLP:journals/pc/Palyvos-Giannas19} attaches to every tuple a constant-size annotation (an identifier and pointers to the tuples it was derived from) so that the annotations of an execution form a provenance graph, which is traversed backward from each sink output to retrieve its contributing source tuples. Ananke \cite{DBLP:journals/pvldb/Palyvos-Giannas20} extends \cite{DBLP:journals/pc/Palyvos-Giannas19} to support {\em forward provenance}, identifying source tuples that may  affect future results, while \cite{DBLP:journals/pvldb/Palyvos-Giannas22} supports why-not provenance for streams. These three generate provenance eagerly, while the dataflow runs. LPStream \cite{DBLP:journals/pacmmod/YamadaKSAM25} is \emph{lazy}: the dataflow runs with checkpointing but without provenance generation, and when provenance is requested for selected outputs, the processing is replayed from a checkpoint to reconstruct it. Lazy provenance only postpones the cost: each request replays the revisited data, and replayable sources and checkpoints must be retained. 
% Moreover, the replayed provenance is still tuple-level, so quantifying a source's contribution requires a further aggregation step.

s2p~\cite{ye2021s2p} analyzes abnormal results in Flink dataflows. Its online mode returns the set of source tuples of an output selected by the user, and its offline mode replays the job from a checkpoint to record the intermediate tuples of that output. 
%s2p calls its online mode coarse-grained, but 
Neither mode returns counts per channel as \name does. 
Counting the source tuples of the online mode gives distinct tuples rather than contributions, since a tuple that reaches the output along two branches of a multiplex appears once. These tuples do not record the branch they followed, so path-based contributions (\S\ref{sec:instr:path}) cannot be derived from them. 

A temporal extension of fine-grained provenance maps an output to the historical versions of the inputs that were valid when the computation occurred \cite{chen2012temporal,widiaatmaja2025demonstration}. 
% \rwcheck{\cite{jiang2025tflag} (TFLAG) detects APT attacks on temporal provenance graphs; it does not map outputs to historical input versions. It belongs with Reha et al.\ at the end of this paragraph.} 
TAP/DTaP \cite{zhou2011tap, zhou2012distributed} use distributed Datalog to capture temporal provenance for protocol debugging, Zeno \cite{wu2019zeno} diagnoses performance problems, and 
%Reha et al. 
%Ref.
\cite{reha2023anomaly,jiang2025tflag} detect security anomalies in 
temporal provenance graphs.

All these systems identify the contributing tuples, so their meta-data and retrieval effort grow with the number of tuples; the per-tuple meta-data of \name depend only on the number $m$ of channels.

% All these systems answer \textit{which} source tuples (or which of their versions) contributed to an output: whether the answer is materialized eagerly or reconstructed by replay, the meta-data and the retrieval effort grow with the number of tuples, and quantifying contributions requires aggregating tuple-level results. How-much
% provenance targets the quantities directly, with meta-data whose
% size depends only on the number $m$ of tracked channels.
% \rwcheck{since \S\ref{sec:def:howmuch} the unit is the channel (including virtual sources): ``number of channels $m$''.} 
%Our \name framework treats how-much provenance as a first-class citizen by directly defining, transforming and propagating appropriate meta-data, from which a how-much provenance question for a dataflow output is answered in  $O(m)$ time. 
% and in $O(\log n + m|R|)$
% time for time-window a history of $n$ tracked time range.} \rwcheck{a time-range query costs $O(\log n+m)$ (\S\ref{sec:index:noexp}), not logarithmic time; an output costs $O(m)$, or $O(m_r)$ with sparse annotations (\S\ref{sec:instr:analysis}).}

\looseness=-1
\stitle{Coarse-grained provenance} documents relationships between entire files or datasets \cite{DBLP:journals/pvldb/AmsterdamerDDMST11,DBLP:journals/vldb/HerschelDL17,DBLP:journals/nar/HullWSGPLO06,DBLP:journals/concurrency/LudascherABHJJLTZ06,DBLP:conf/sigmod/MiaoCD17, DBLP:conf/cidr/OlstonS11}, serving system-level auditing and data reproducibility. Such systems capture workflow dependencies \cite{DBLP:journals/nar/HullWSGPLO06}, add sub-file provenance to workflows \cite{DBLP:journals/pvldb/AmsterdamerDDMST11}, combine coarse- and fine-grained dependencies \cite{DBLP:conf/cidr/OlstonS11, DBLP:conf/icde/TangSYLYSH19}, or extract table-level lineage from query logs \cite{psallidas2023oneprovenance}.
Among coarse-grained methods, Vijayakumar and Plale~\cite{DBLP:conf/ipaw/VijayakumarP06} track provenance for near real-time stream filtering at the granularity of a derived stream, to avoid the overhead of per-event provenance.
% \rwcheck{\cite{DBLP:conf/ipaw/VijayakumarP06} is coarse-grained provenance for \emph{streams}, the closest work to R1.O2's ``aggregate (coarse) view'' of stream provenance, yet it only appears in the citation list above; consider one sentence contrasting it with how-much provenance. \cite{DBLP:journals/vldb/HerschelDL17} is a survey, not a system.} 
None of these systems quantifies the contribution of a dataset, or of a path, to a given output;
%All these systems record which datasets feed which across an organization, but they neither quantify the contribution of a dataset to a given output nor consider the workflow paths between sources and outputs. 
our how-much provenance shares their coarse granularity, but quantifies how many contributions each channel made to every individual output.

\looseness=-1
\stitle{Provenance models.} In the taxonomy of~\cite{DBLP:journals/ftdb/CheneyCT09}, why-, how- and where-provenance identify the input data underlying an output.
Where-provenance records the input locations an output value was copied from. Streams do not retain these inputs, and in a windowed aggregate only the grouping key is copied, not the computed value. How-much provenance instead counts the contributions of each channel in a self-contained counter, without identifying any tuple. Provenance semirings~\cite{DBLP:conf/pods/GreenKT07} annotate results with polynomials in $\mathbb{N}[X]$ and extend to aggregates~\cite{DBLP:conf/pods/AmsterdamerDT11}; Langhi et al.~\cite{DBLP:journals/pvldb/LanghiBT25} use them to map integrity-constraint violations in input streams to the results of continuous queries. How-much provenance is an image of how-provenance that drops tuple identities but keeps multiplicities per channel (see \S\ref{sec:semirings}). Perm~\cite{DBLP:conf/icde/GlavicA09} computes provenance by rewriting SQL queries; such a rewrite could add $m$ count columns to a declarative query, but not to a dataflow of user-defined operators, as in Flink's DataStream API, so \name instruments the operators. Causality and responsibility~\cite{DBLP:journals/pvldb/MeliouGMS10} and the Shapley value of facts~\cite{DBLP:conf/icdt/LivshitsBKS20,DBLP:conf/sigmod/DeutchFKM22} quantify how much an input fact \emph{influences} a query answer over a static database, which is hard to compute in general; how-much provenance counts \emph{participation} instead (\S\ref{sec:instr:howmuch}) in $O(m)$ time per output, while the dataflow runs. Provenance summarization~\cite{DBLP:conf/cikm/AinyBDDM15,DBLP:journals/pvldb/LeeLG20} approximates large provenance by concise summaries, whereas how-much provenance is an exact summary of a fixed form.
%, maintained online.

\stitle{Training-data attribution.} Dataset audits~\cite{DBLP:journals/natmi/LongpreMCOSBMKKPWSBWVPH24, DBLP:conf/iclr/Longpre0CTMBMOD25} and lineage reconstruction for post-training corpora~\cite{DBLP:conf/acl/LiSPZGLZPLWHLZW26} trace a dataset to its sources. Influence functions~\cite{DBLP:conf/icml/KohL17} and Data Shapley~\cite{DBLP:conf/icml/GhorbaniZ19} estimate how much each training example influences a model; like the Shapley value of facts, they measure non-compositional influence (\S\ref{sec:instr:howmuch}).

\stitle{Quantitative provenance.}
Closest to our work is provenance that carries quantities rather than identities. Flow provenance \cite{kosyfaki2022provenance} tracks how quantities exchanged in temporal interaction networks propagate and mix over time. Its graph model, in which nodes buffer and forward indistinguishable units, does not express selections, transformations, windowed aggregation or join operators,
% of a dataflow, 
where the contribution of each source is determined by the operators it passes through. A recent vision paper \cite{kosyfaki2026does} introduces temporal attribution, a quantitative temporal flow analysis between dataflow operators, without implementation or evaluation. %abstractly and without an implementation or an evaluation. 
Inspired by it, we formalize how-much provenance for streaming operator DAGs, maintain it by operator instrumentation per channel, index it for time-range queries, and evaluate it experimentally. 

\section{Conclusion and Future Work}\label{sec:conclusion}

We studied how-much provenance (HMP), which counts how much each source, predicate over its tuples, or path contributes to the outputs of a streaming dataflow. We characterized it as an image of how-provenance that forgets tuple identities but keeps their multiplicities. Our \name framework computes HMP during processing with one counter per channel, independently of the number of contributing tuples, and indexes it as prefix sums to answer temporal and versioning queries in logarithmic time. Experiments show that \name has lower overhead and faster queries than fine-grained and polynomial provenance, and stays exact under bounded disorder, parallelism, and failures. Future work includes forward how-much provenance, why-not how-much provenance, a lazy variant for rare queries, and influence-based how-much provenance (\S\ref{sec:instr:howmuch}). %(\S\ref{sec:instr:howmuch}).}

%We studied how-much provenance, i.e., how much each source or path contributes to the outputs of a streaming dataflow, and showed that \name computes it with $O(m)$ meta-data per tuple at a small runtime overhead and, with prefix sums, answers temporal queries in microseconds. Future work includes forward how-much provenance, why-not how-much provenance, a lazy variant for rare queries, and influence-based how-much provenance (\S\ref{sec:instr:howmuch}). %(\S\ref{sec:instr:howmuch}).}

\bibliographystyle{ACM-Reference-Format}
\bibliography{references}

\end{document}